\documentclass[letterpaper]{article} 
\usepackage{aaai2027}  
\usepackage[hyphens]{url}  
\usepackage{graphicx} 
\usepackage{natbib}  
\usepackage{caption} 
\usepackage{algorithm}
\usepackage{algorithmic}

\usepackage{newfloat}
\usepackage{listings}

\usepackage{booktabs}
\usepackage{tabularx}
\usepackage{multirow}
\usepackage{makecell}
\usepackage{adjustbox}
\usepackage{float}
\usepackage{colortbl}
\usepackage{amsmath}
\usepackage{amssymb}
\usepackage{enumitem}
\usepackage[most]{tcolorbox}
\usepackage{listings}
\usepackage[most]{tcolorbox}

\lstdefinestyle{promptstyle}{
	basicstyle=\ttfamily\footnotesize,
	breaklines=true,
	breakatwhitespace=false,
	columns=fullflexible,
	keepspaces=true,
	showstringspaces=false,
	showspaces=false,
	showtabs=false,
	tabsize=4,
	aboveskip=0pt,
	belowskip=0pt
}

\newtcblisting{promptbox}[2][]{%
	enhanced,
	breakable,
	colback=gray!4,
	colframe=black!60,
	boxrule=0.8pt,
	arc=3pt,
	left=6pt,
	right=6pt,
	top=6pt,
	bottom=6pt,
	fonttitle=\bfseries,
	title={#2},
	listing only,
	listing options={style=promptstyle},
	#1
}

\DeclareCaptionStyle{ruled}{labelfont=normalfont,labelsep=colon,strut=off} 
\floatstyle{ruled}
\newfloat{listing}{tb}{lst}{}
\floatname{listing}{Listing}

\usepackage{booktabs}

\title{T-MEM: Version-Aware Evidence Retrieval for Long-Term LLM Agent Memory}
\author{
	Jinying Xiao\textsuperscript{\rm 1},
	Bin Ji\textsuperscript{\rm 1}\corresponding,
	Jianling Li\textsuperscript{\rm 1},
	Xiaopeng Li\textsuperscript{\rm 1},
	Shasha Li\textsuperscript{\rm 1}\corresponding,\\
	Xiaodong Liu\textsuperscript{\rm 1}\corresponding,
	Jun Ma\textsuperscript{\rm 1},
	Luxiang Guo\textsuperscript{\rm 1},
	Jie Yu\textsuperscript{\rm 1}\corresponding
}

\affiliations{
	\textsuperscript{\rm 1}National University of Defense Technology\\
	\{jinyingxiao, jibin, jianlingl,
	xiaopengli, shashali, liuxiaodong,
	majun, lxg, yj\}@nudt.edu.cn
}

\begin{document}

\maketitle

\begin{abstract}
Long-term LLM agents must reconstruct a user’s current state from interaction histories containing information that evolves over time. Although recent memory systems improve memory organization and temporal maintenance, their retrieval mechanisms often continue to prioritize semantic relevance. Consequently, retrieved records may be topically relevant yet have been superseded by later updates.
To address these limitations, we propose T-MEM, a version-aware framework that preserves both factual evidence and its evolution. T-MEM formulates long-term memory retrieval as constructing a reliable evidence context for inferring the user's current state. During memory construction, it canonicalizes extracted facts, organizes them into semantic slots and fact families, and maintains version chains that indicate whether a newly observed fact confirms an earlier one, remains valid alongside it, or supersedes it. During retrieval, T-MEM grounds each query into structured constraints and adaptively combines structural retrieval with complementary semantic retrieval. It then packages the selected facts with their source events and provides a confidence signal to identify cases where the available evidence is insufficient or inconsistent.
Experiments on LoCoMo and LongMemEval-S with two LLM backbones show that T-MEM achieves the strongest overall performance, with maximum relative gains of 6.3\% and 18.9\% over the strongest baselines, respectively. It also consistently provides more trustworthy retrieval results while maintaining compact contexts and moderate retrieval latency. Ablation studies show that version-aware organization and structural retrieval improve evidence quality. 
\end{abstract}

\begin{figure}[t]
	\centering
	\includegraphics[width=1\linewidth]{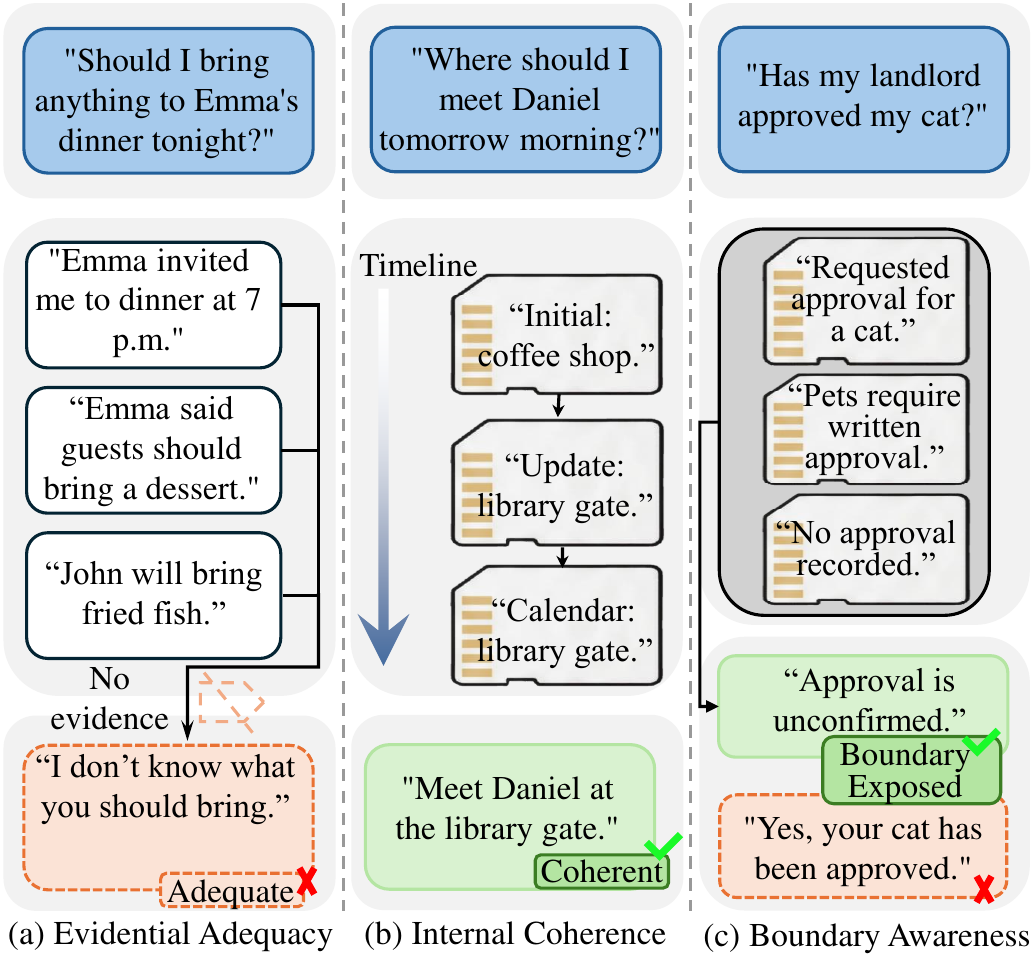}
	\caption{The three dimensions of trustworthiness proposed in this paper: (a) the retrieved context contains the critical evidence necessary to support the answer; (b) the retrieved context is free of internal conflicts; (c) the agent memory system explicitly reveals when a query cannot be supported by the current memory. The green rectangle represents the desired behavior, while the red rectangle represents the violation.}
	\label{fig:three}
\end{figure}

\begin{figure*}[t] 
	\centering
	\includegraphics[width=1\textwidth]{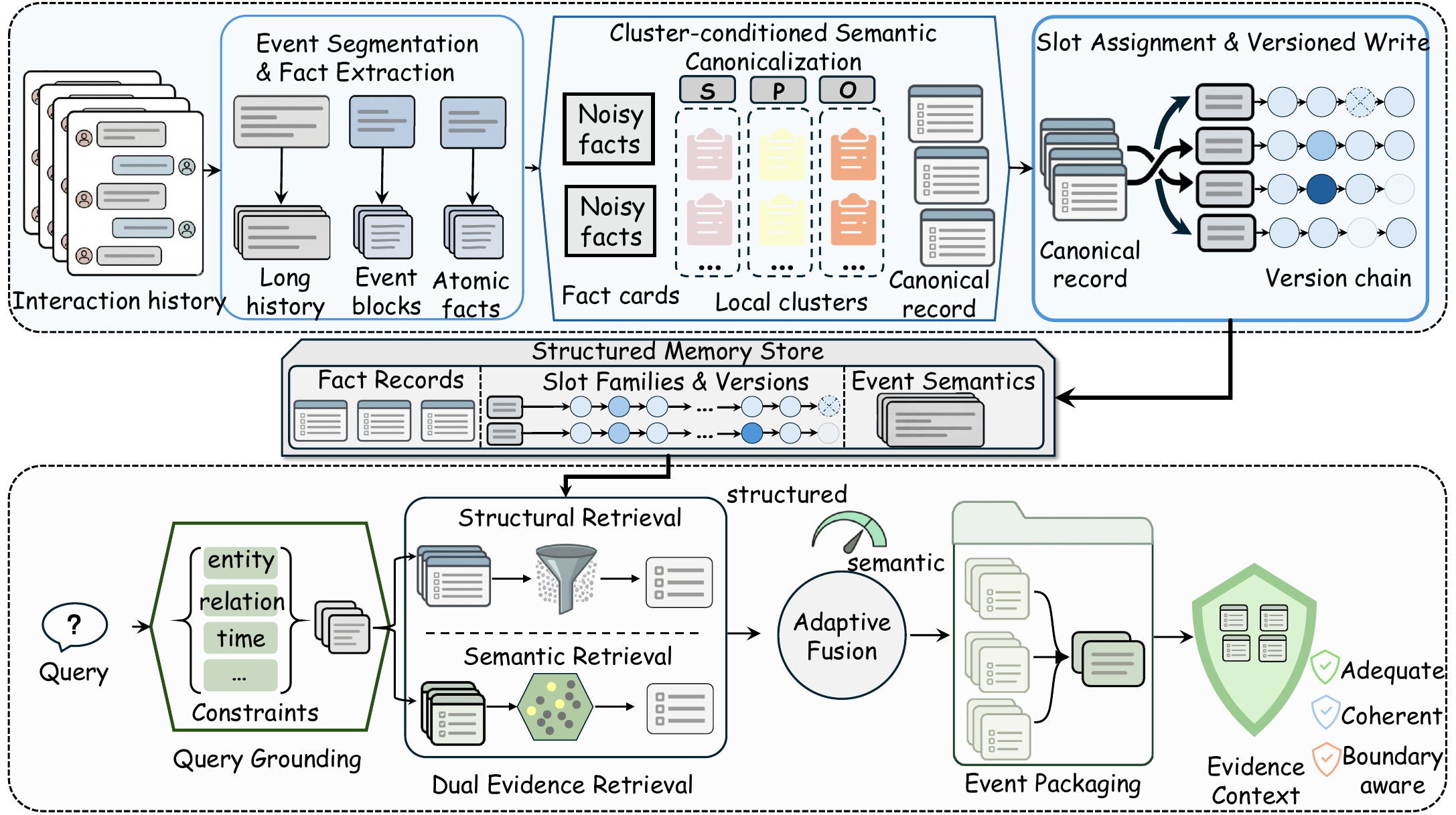} 
	\caption{Overview of T-MEM. At the construction level (the blue rectangle), the interaction history is divided into events and facts, normalized, and written into semantic slots, fact families, and version chains. At the retrieval level (the green rectangle), the query is transformed into constraints, and dual-channel retrieval, adaptive fusion, and event packaging operations are performed.}
	\label{fig:overall}
\end{figure*}

\section{Introduction}

Long-term memory is essential for LLM agents that interact with users across sessions. It enables agents to retain information beyond the current context and use past interactions to provide consistent and personalized responses~\cite{park2023generative,zhong2024memorybank,packer2023memgpt}. Prior work has developed various methods for organizing and retrieving information from extended interaction histories~\cite{rasmussen2025zep,li2025memos,chhikara2025mem0}. Representative methods preserve past interactions using evolving note networks, temporal knowledge graphs, hierarchical storage, and adaptive event segmentation~\cite{xu2025mem,nan2025nemori}. These methods improve access to information distributed across long conversations, but they mainly focus on identifying relevant records and provide limited support for determining how the information has changed over time.

This limitation is important because information about a user may be repeatedly revised across sessions. For example, a user may first arrange to meet at a coffee shop and later change the location to a library entrance. Both records are relevant to the question ``Where should we meet?'', but relevance alone cannot determine that the later location replaces the earlier one. As illustrated in Figure~\ref{fig:three}, we identify three common failures: the retrieved context may omit facts needed to answer the query, include an earlier record together with its replacement, or lead the model to answer when the current memory provides insufficient evidence. \textbf{Reliable long-term memory must therefore preserve how new information updates prior facts and retrieve evidence that accurately reflects the user's current state.}

To address these limitations, we propose \textbf{T-MEM}, a version-aware long-term memory framework that preserves factual evidence together with its evolution. T-MEM formulates retrieval as constructing an evidence context: given a query $q$, the system retrieves relevant facts and organizes their evolutionary relations to determine which facts remain valid, which facts can be jointly used, and which earlier facts have been superseded. During memory construction, T-MEM canonicalizes atomic facts and organizes semantically equivalent or evolving records into fact families and version chains. During retrieval, it combines structural retrieval with semantic retrieval, adaptively fuses the two channels, and restores the event context associated with the selected facts. A retrieval confidence signal further indicates whether the constructed context provides sufficient and coherent evidence for answering the query.

We evaluate T-MEM on LoCoMo~\cite{maharana2024evaluating} and LongMemEval-S~\cite{wu2024longmemeval} using two LLM backbones. T-MEM achieves the strongest overall performance on both benchmarks, yielding maximum relative improvements of 6.3\% on LoCoMo and 18.9\% on LongMemEval-S over the strongest baselines. Further analyses show consistent gains in evidential adequacy, internal coherence, and boundary awareness.

Our contributions are as follows:

\begin{itemize}
	\item We identify current state reconstruction as a problem in long-term agent memory and characterize retrieval trustworthiness along three dimensions: evidential adequacy, internal coherence, and boundary awareness.
	
	\item We propose T-MEM, which groups semantically related facts into shared slots and traces how they evolve through version chains. This organization enables the retriever to distinguish current evidence from outdated records and select information according to both its validity and relevance to the query.
	
	\item Extensive experiments on LoCoMo and LongMemEval-S with two LLM backbones demonstrate that T-MEM consistently outperforms strong baselines in both Overall performance and the three evaluated dimensions of trustworthiness, while maintaining compact retrieval contexts and moderate retrieval latency.
\end{itemize}

\section{Related Work}

\subsection{Agent Memory Architectures}

Agent memory research increasingly treats memory as a structured and adaptive runtime resource. MemoryBank supports the storage, retrieval, and updating of conversational memories \cite{zhong2024memorybank}. Later systems introduce richer forms of organization: A-MEM builds evolving note networks \cite{xu2025mem} and Memory OS coordinates multiple memory layers \cite{li2025memos}. Nemori further studies memory formation through adaptive episode segmentation \cite{nan2025nemori}.

Zep organizes accumulated experiences as relational structures and encodes temporal validity to support associative retrieval and memory maintenance \cite{rasmussen2025zep}. Its primary objective is to maintain an evolving memory store. Our work instead focuses on retrieval reliability: semantically relevant records may still be obsolete or mutually incompatible for a particular query. We therefore use fact evolution as a retrieval constraint to construct evidence that reflects the valid state without mixing incompatible records.

\subsection{Retrieval Context Quality}

Recent studies show that relevance alone cannot guarantee useful retrieval context. Sufficient Context distinguishes evidence availability from a model's ability to use that evidence \cite{jorensufficient}, while H{\"a}gstr{\"o}m et al. show that realistic retrieval contexts are often noisy and incomplete \cite{hagstrom2025reality}. Other methods improve context quality through joint ranking and generation \cite{yu2024rankrag}, retrieval without fixed chunks \cite{qian2024grounding}, editable memory graphs \cite{wang2024crafting}, or reflective adaptation of memory and retrieval policies \cite{tan2025prospect}.

These studies primarily address irrelevant content, fragmented evidence, and retrieval adaptation. Our work considers a distinct source of unreliability in evolving interaction histories: retrieved records can remain individually relevant while differing in current validity or becoming incompatible when combined. This perspective connects retrieval context quality with fact evolution, an issue that remains underexplored across the two research areas.

\section{Method}

Given an interaction history $\mathcal{H}_t$, a memory store
$\mathcal{M}_t$, and a query $q$, T-MEM produces two outputs: a
query-specific evidence context $E_q$ and a retrieval confidence score
$c_q$. The context $E_q$ contains the selected facts, their version
status, and the corresponding event-level information. The confidence
score $c_q$ estimates whether these facts provide sufficient and
consistent support for answering the query.

T-MEM consists of two coupled components: version-aware memory
organization and dual-channel evidence retrieval. The former organizes
facts into semantic slots and records how later facts confirm, coexist
with, or replace earlier facts. The latter retrieves candidate records
through structural and semantic channels, fuses their scores, and
packages the selected records with their source events.

\subsection{Version-aware Memory Organization}

T-MEM first segments the interaction history into temporally ordered events $\{e_j\}$ and extracts atomic facts $\{f_{j,i}\}$ from each event. Each atomic fact is extracted as a minimal subject--predicate--object assertion, optionally with time, polarity, and scope attributes. For a fact $f$ in event $e_j$, T-MEM converts it into a structured evidence record:
\begin{equation}
	r=\Phi(f,e_j)
	=
	\bigl\langle
	\mathrm{id}(f),\mathrm{id}(e_j),
	\mathbf{a}(f),\mathbf{b}(r)
	\bigr\rangle ,
\end{equation}
where $\mathbf{a}(f)=(s,p,o,\tau,\eta,\rho,\gamma)$ denotes the semantic and operational fields of the fact. Specifically, $(s,p,o)$ denote the subject, predicate, and object, $\tau$ denotes the fact type, $\eta$ denotes the write-operation semantics, $\rho$ denotes polarity, and $\gamma$ denotes scope information. The status field $\mathbf{b}(r)=(\kappa(r),v(r),\mathrm{stat}(r))$ records the semantic slot, version index, and validity status of the evidence. This representation converts raw natural-language memory into evolvable evidence units \cite{galarraga2014canonicalizing}.

The core mechanism of T-MEM is to organize structured records around semantic slots. For a record $r$, its semantic slot is defined as
\begin{equation}
	\kappa(r)=h\bigl(s,p,\chi(r)\bigr),
\end{equation}
where $h(\cdot)$ is a slot mapping function, and $\chi(r)$ denotes an auxiliary slot parameter determined by the fact type. More specifically, the slot key is constructed from the normalized subject, predicate, and type-dependent parameter. In implementation, $h(\cdot)$ can be instantiated as a deterministic key function after normalization. For subject-attribute facts, $\chi(r)$ can be empty; for relational facts, $\chi(r)$ usually contains object information; for facts that depend on specific conditions, $\chi(r)$ can also contain scope or contextual constraints.

Records mapped to the same semantic slot form a fact family, denoted as
\begin{equation}
	\mathcal{G}_{\kappa}=\{r'\in\mathcal{F}_t\mid\kappa(r')=\kappa\}.
\end{equation}

A semantic slot represents a state variable identified by its normalized subject, predicate, type, and relevant scope. Records describing alternative values of the same state variable are assigned to the same fact family, where their temporal and operational relations determine whether they confirm, coexist with, or supersede one another.

For each fact family, T-MEM maintains a version-aware status chain. Let $R_j=\{r_{j,i}\}_{i=1}^{m_j}$ denote the records extracted from event $e_j$. The write process is abstracted as
\begin{equation}
	\mathcal{M}_{j}
	=
	\mathcal{V}
	\bigl(
	\mathcal{M}_{j-1},R_j
	\bigr),
\end{equation}
where $\mathcal{V}$ denotes the versioned write operator based on semantic slots. Its implementation details are provided in Appendix~A.1. For each newly written record $r$, the system updates its version index $v(r)$ and status field $\mathrm{stat}(r)$ according to slot consistency, polarity relation, temporal order, and write-operation semantics $\eta$. This process determines whether the new record provides equivalent support, coexists as another valid state, or replaces previous evidence and advances the version chain. As a result, records within the same semantic slot form a status-aware version chain, allowing the system to distinguish current evidence, outdated evidence, and conflicting evidence.

To reduce slot assignment errors caused by expression drift and extraction noise, T-MEM introduces Cluster-conditioned Semantic Canonicalization (CSC). Before slot assignment, facts within the same local semantic cluster are canonicalized according to cluster-level subject, predicate, and object anchors:
\begin{equation}
	\tilde{r}
	=
	\Phi
	\bigl(
	\Gamma_{\mathrm{csc}}(f\mid\mathcal{C}_m),
	e_j
	\bigr),
\end{equation}
where $\mathcal{C}_m$ denotes a local semantic cluster, and $\Gamma_{\mathrm{csc}}$ denotes the cluster-conditioned canonicalization operator. CSC stabilizes fact representations before writing, reducing the risk that synonymous expressions are assigned to different slots or that different semantic states are incorrectly merged into the same slot. The implementation details of CSC are given in Appendix~A.2.

In addition to these structured records, T-MEM preserves semantic representations of the original events as complementary information. The resulting memory store consists of structured records $\mathcal{F}_t$, fact families organized by semantic slots $\mathcal{G}_t$, and event representations $\mathcal{Z}_t$. Structured records support precise status matching and reliable version judgment, while event representations retain the local interaction context that structured fields alone cannot fully capture.

\subsection{Dual-channel Evidence Retrieval}
\label{sec:method-retrieval}

During retrieval, T-MEM constructs candidate evidence over the structured memory store. Given a query $q$, the system first grounds it into the symbolic space of memory records:
\begin{equation}
	\psi(q)
	=
	\bigl\langle
	s_q,p_q,o_q,\gamma_q,\delta_q
	\bigr\rangle ,
\end{equation}
where $s_q$, $p_q$, and $o_q$ denote subject, predicate, and object constraints, $\gamma_q$ denotes the scope constraint, and $\delta_q$ denotes the status-related constraint.

T-MEM then constructs candidate evidence through both a structural channel and a semantic channel. The structural channel retrieves records whose fields and version status match the query constraints:
\begin{equation}
	\mathcal{S}_q
	=
	\{r\in\mathcal{F}_t
	\mid
	\mathrm{Match}_{\mathrm{str}}(r,\psi(q))>\epsilon_s\}.
\end{equation}

Here, $\mathrm{Match}_{\mathrm{str}}$ measures the alignment between query constraints and the structured fields of a record, including subject, predicate, object, scope, and version status. Structural retrieval provides high-precision evidence and can filter outdated or mismatched records that are inconsistent with the current query state.

Meanwhile, the semantic channel retrieves complementary evidence through lexical retrieval and dense semantic retrieval, denoted as
\begin{equation}
	\mathcal{T}_q
	=
	\mathcal{T}_{\mathrm{lex}}(\mathcal{M}_t,q)
	\cup
	\mathcal{T}_{\mathrm{sem}}(\mathcal{M}_t,q)
\end{equation}
This channel recovers evidence that is semantically supportive but difficult to fully align with structured fields \cite{lee2023complementarity}. The final candidate pool is
\begin{equation}
	\mathcal{D}_q=\mathcal{S}_q\cup\mathcal{T}_q .
\end{equation}

In candidate fusion, T-MEM dynamically adjusts the relative weights of the structural channel and the semantic channel according to the structural determinability of the query. Structural determinability measures whether the query contains explicit entities, relations, scopes, or temporal constraints that can be matched with structured records. For any candidate record $r\in\mathcal{D}_q$, its fused evidence score is defined as
\begin{equation}
	\mathrm{score}(r\mid q)
	=
	w_s(q)\bar{s}_s(r\mid q)
	+
	w_t(q)\bar{s}_t(r\mid q).
\end{equation}

Here, $\bar{s}_s(r\mid q)$ and $\bar{s}_t(r\mid q)$ denote the normalized scores from the structural channel and the semantic channel, respectively, with $w_s(q)+w_t(q)=1$. The detailed weight computation is given in Appendix~A.3. For structurally clear queries, the system increases the structural retrieval weight to prioritize evidence with more reliable field and status matches. For structurally weak or semantically open queries, the system increases the role of semantic retrieval. When neither channel provides sufficient support, the system preserves the answer boundary to avoid forced answer generation under insufficient evidence.

After scoring, T-MEM selects the highest-scoring records and packages
each record with its source event to construct the final evidence
context:
\begin{equation}
	E_q
	=
	\mathcal{P}
	\bigl(
	\mathrm{TopK}_{r\in\mathcal{D}_q}
	\mathrm{score}(r\mid q)
	\bigr).
\end{equation}

Here, $\mathcal{P}$ denotes event-aware packaging. The resulting
context $E_q$ contains the selected facts, their validity status, and
the local interaction context from which they were extracted.

Finally, T-MEM constructs a retrieval confidence signal and uses it for answer generation:
\begin{equation}
	\hat{y}_q
	=
	\mathcal{G}_{\mathrm{ans}}
	\bigl(q,E_q,\mathrm{Conf}_{\mathrm{ret}}(q)\bigr).
\end{equation}
where $\mathrm{Conf}_{\mathrm{ret}}(q)=\Gamma_{\mathrm{conf}}(\mathcal{D}_q,E_q)$ aggregates three retrieval-side signals: high-scoring evidence strength, agreement between the structural and semantic channels, and consistency among the selected records. This confidence score serves as an explicit quality signal, helping the model distinguish evidence-sufficient states from undersupported states and calibrate the decision between answering and abstaining. Its implementation details are provided in Appendix~A.4.

\begin{table*}[htb]
	\centering
	
	\setlength{\tabcolsep}{7pt}
	\resizebox{\textwidth}{!}{%
		\begin{tabular}{c|l|c c c c|c}
			\toprule
			\textbf{LLM}
			& \textbf{Method}
			& \textbf{1. Multi-Hop}
			& \textbf{2. Temporal}
			& \textbf{3. Open-Domain}
			& \textbf{4. Single-Hop}
			& \textbf{Overall} \\
			\midrule
			
			\multirow{10}{*}{
				\rotatebox[origin=c]{90}{\textbf{GPT-4o-mini}}
			}
			& Full-Context
			& \underline{72.34}
			& 58.88
			& 59.38
			& 72.41
			& 68.76 \\
			\cmidrule{2-7}
			
			& A-MEM
			& 61.70
			& 64.49
			& 40.62
			& 76.58
			& 69.09 \\
			
			& LangMem
			& 62.06
			& 23.36
			& 47.92
			& 71.11
			& 58.05 \\
			
			& Mem0
			& 67.02
			& 55.45
			& 51.04
			& 72.89
			& 66.82 \\
			
			& Nemori
			& 65.25
			& 71.03
			& 44.79
			& 82.05
			& 74.35 \\
			
			& Self-RAG
			& 69.15
			& 64.80
			& 34.38
			& \underline{88.35}
			& 76.56 \\
			
			& LightMem$_{\text{ICLR}}$
			& 71.28
			& 72.27
			& 59.38
			& 79.79
			& 75.39 \\
			
			& LightMem$_{\text{ACL}}$
			& 67.38
			& 64.80
			& 54.17
			& 75.98
			& 70.71 \\
			
			& Zep
			& 71.99
			& \underline{74.45}
			& \underline{66.67}
			& 88.11
			& \underline{80.97} \\
			
			& \textbf{T-MEM (Ours)}
			& \textbf{80.14} ($\uparrow$ 10.8\%)
			& \textbf{81.31} ($\uparrow$ 9.2\%)
			& \textbf{70.83} ($\uparrow$ 6.2\%)
			& \textbf{90.49} ($\uparrow$ 2.4\%)
			& \textbf{85.46} ($\uparrow$ 5.5\%) \\
			
			\midrule
			
			\multirow{10}{*}{
				\rotatebox[origin=c]{90}{\textbf{GPT-4.1-mini}}
			}
			& Full-Context
			& 76.60
			& 72.59
			& 57.29
			& 79.79
			& 76.30 \\
			\cmidrule{2-7}
			
			& A-MEM
			& 71.99
			& 74.77
			& 58.33
			& 79.90
			& 76.04 \\
			
			& LangMem
			& 74.47
			& 61.06
			& 67.71
			& 86.92
			& 78.05 \\
			
			& Mem0
			& 62.41
			& 57.32
			& 44.79
			& 66.47
			& 62.47 \\
			
			& Nemori
			& 75.18
			& \underline{77.57}
			& 51.04
			& 84.90
			& 79.48 \\
			
			& Self-RAG
			& 75.89
			& 75.08
			& 54.17
			& 90.13
			& 82.14 \\
			
			& LightMem$_{\text{ICLR}}$
			& 79.43
			& \underline{77.57}
			& 52.08
			& 83.83
			& 79.74 \\
			
			& LightMem$_{\text{ACL}}$
			& 72.70
			& 69.78
			& 60.42
			& 77.88
			& 74.16 \\
			
			& Zep
			& \underline{81.91}
			& 77.26
			& \textbf{75.00}
			& \underline{90.84}
			& \underline{85.39} \\
			
			& \textbf{T-MEM (Ours)}
			& \textbf{87.23} ($\uparrow$ 6.5\%)
			& \textbf{90.03} ($\uparrow$ 16.1\%)
			& \underline{73.96} ($\downarrow$ 1.4\%)
			& \textbf{94.17} ($\uparrow$ 3.7\%)
			& \textbf{90.78} ($\uparrow$ 6.3\%) \\
			
			\bottomrule
		\end{tabular}
		}
	
	\caption{
		Main performance results of the two backbones on the LoCoMo dataset.
		All metrics are reported as LLM-as-a-Judge scores
		(\%, higher is better).
		Values in parentheses indicate the relative change (\%) compared with
		the strongest baseline under the same backbone. LightMem$_{\text{ICLR}}$ and LightMem$_{\text{ACL}}$ denote two independently proposed methods sharing the same name. Best and second-best results are marked in \textbf{bold} and
		\underline{underline}, respectively.
	}
	\label{tab:main_exp}
\end{table*}

\section{Experiments}
This section evaluates our method in terms of answering performance, evidence sufficiency, and boundary awareness. We compare it with representative memory baselines under a unified setting to examine whether Version-aware memory organization and retrieval better support reliable answering.

\subsection{Experimental Setup}

\textbf{Datasets.} We evaluate on two long-term conversational memory benchmarks. LoCoMo \cite{maharana2024evaluating} contains 10 high-quality long conversations, each with around 600 turns, 16K tokens, and up to 32 sessions, covering long-range QA and event summarization. It is suitable for evaluating memory systems under long temporal horizons and complex multi-turn dependencies. LongMemEval-S \cite{wu2024longmemeval} contains 500 manually constructed questions targeting information extraction, multi-session reasoning, temporal reasoning, knowledge updates, and abstention, emphasizing user-state tracking and unanswerable-case detection. More dataset details are provided in Appendix B.

\textbf{Baselines.} We mainly compare T-MEM with several recent and representative long-term memory methods, including A-MEM (NeurIPS 2025) \cite{xu2025mem}, Nemori (ACL 2026) \cite{nan2025nemori}, Zep (arXiv 2025) \cite{rasmussen2025zep}, LightMem~(ACL~2026)~\cite{zhang2026lightweight}, and LightMem (ICLR 2026) \cite{fang2025lightmem}. Detailed baseline descriptions and implementation details are provided in Appendix C.

\textbf{Evaluation Protocol.} Following prior work \cite{liu2023g}, we adopt an LLM-as-a-Judge protocol and use GPT-4o to assess answer correctness, which better captures semantic alignment than lexical metrics such as F1 or BLEU.

\begin{table*}[bt]
	\centering
	\setlength{\tabcolsep}{6pt}
	\renewcommand{\arraystretch}{1.05}
	\resizebox{\textwidth}{!}{%
		\begin{tabular}{clccccccc}
			\toprule
			\textbf{Model} & \textbf{Method} & \textbf{SS-User} & \textbf{SS-Asst} & \textbf{SS-Pref} & \textbf{Multi-S} & \textbf{Know.\ Upd} & \textbf{Temp.\ Reas} & \textbf{Overall} \\
			\midrule
			\multirow{8}{*}{\rotatebox[origin=c]{90}{\textbf{GPT-4o-mini}}}
			& Full-Context       & 77.14 & 46.43 & 36.67 & 44.87 & 45.36 & 33.83 & 46.21 \\
			& A-MEM              & 90.00 & 53.57 & 40.00 & 48.87 & 64.10 & 47.37 & 56.60 \\
			& Zep                & \textbf{92.86} & 75.00 & 53.33 & 47.37 & 74.36 & 54.14 & 63.20 \\
			& Mem0               & 81.43 & 41.07 & 60.00 & 45.86 & 70.51 & 39.85 & 53.40 \\
			& MemOS              & 80.00 & 64.29 & 30.00 & 30.83 & 48.72 & 32.33 & 44.60 \\
			& LightMem$_{\text{ICLR}}$           & 84.29 & 32.14 & \underline{66.67} & \underline{66.17} & \underline{75.64} & \underline{66.92} & \underline{66.60} \\
			& LightMem$_{\text{ACL}}$           & 74.29 & 60.71 &50.00  &42.11  &60.26  &51.13  & 54.40 \\
			& Nemori             & 88.57 & \underline{82.14} & 46.67 & 51.88 & 62.82 & 62.41 & 64.60 \\
			& \textbf{T-MEM (Ours)} & \underline{91.43} & \textbf{89.29} & \textbf{73.33} & \textbf{69.92} & \textbf{76.92} & \textbf{80.45} & \textbf{79.20} ($\uparrow$ 18.9\%) \\
			\midrule
			\multirow{7}{*}{\rotatebox[origin=c]{90}{\textbf{GPT-4.1-mini}}}
			& Full-Context           & 80.00 & 41.07 & 56.67 & 46.62 & 43.59 & 31.58 & 46.80 \\
			& A-MEM              & 88.57 & 57.14 & 46.67 & 52.63 & 69.23 & 58.65 & 62.00 \\
			& Zep                & \underline{92.86} & 80.36 & 53.33 & 59.40 & 73.08 & 65.41 & 69.80 \\
			& MemOS              & 85.71 & 64.29 & 50.00 & 54.14 & 60.26 & 60.90 & 62.20 \\
			& LightMem$_{\text{ICLR}}$           & 90.00 & 28.57 & \textbf{76.67} & \underline{60.90} & \underline{76.92} & \textbf{84.21} & \underline{71.00} \\
			& LightMem$_{\text{ACL}}$           & 77.14 & 75.00 & 66.67 & 45.86 & 69.23 & 61.65 & 62.60 \\
			& Nemori             & 87.14 & \underline{80.36} & 66.67 & 55.64 & 75.64 & 72.18 &\underline{71.00}  \\
			& \textbf{T-MEM (Ours)}            & \textbf{94.29} & \textbf{87.50} & \underline{73.33} & \textbf{68.42} & \textbf{78.21} & \underline{82.71} & \textbf{79.80} ($\uparrow$ 12.4\%) \\
			\bottomrule
		\end{tabular}
	}
	\caption{Main performance results on the LongMemEval-S dataset. All metrics are reported as LLM-as-a-Judge scores (\%, higher is better). Best and second-best results are marked in \textbf{bold} and \underline{underline}, respectively.}
	\label{tab:longmemeval_models}
\end{table*}

\subsection{Main Results}
\textbf{LoCoMo.} Table~\ref{tab:main_exp} reports the detailed results on the LoCoMo benchmark under two backbones. T-MEM achieves consistent gains across different question types, especially on the challenging Multi-Hop and Temporal tasks. Under GPT-4o-mini, it improves over the strongest baseline by 10.8\% and 9.2\%, respectively, confirming its advantage in multi-hop integration, temporal reasoning, and long-range dependency modeling \cite{maharana2024evaluating,chu2024timebench}. These gains suggest that flat or similarity-based memory systems often suffer from evidential fragmentation across distant turns \cite{tan2025prospect}, whereas T-MEM consolidates scattered facts into coherent semantic evolution paths through semantic slots and version chains. Full-Context performs worse despite using substantially more input tokens. This result is consistent with possible interference from stale or distracting records, as well as the general difficulty of utilizing long contexts effectively \cite{liu2024lost,shi2023large}. Across both GPT-4o-mini and GPT-4.1-mini, T-MEM improves Overall by 5.5\% and 6.3\%, demonstrating consistent and robust effectiveness across backbones.

\textbf{LongMemEval-S.} Table~\ref{tab:longmemeval_models} reports the results on the LongMemEval-S benchmark. Under GPT-4o-mini, T-MEM achieves the best Overall score of 79.20, compared with 66.60 from the strongest baseline. It also obtains the best scores on SS-Asst, SS-Pref, Multi-Session, Knowledge Update, and Temporal Reasoning, while its SS-User score is slightly lower than Zep. Under GPT-4.1-mini, T-MEM again achieves the best Overall score of 79.80, compared with 71.00 from the strongest baseline. It obtains the best scores on SS-User, SS-Asst, Multi-Session, and Knowledge Update. Overall, the results indicate that T-MEM achieves the strongest overall performance on LongMemEval-S under both backbones, although it does not outperform all baselines on every individual category. The greater performance gains on LongMemEval-S further suggest that T-MEM is especially effective in longer multi-session dialogues, where facts are more dispersed, frequently updated, and often mixed with obsolete evidence. Semantic slots and fact families consolidate these scattered mentions into shared semantic states, while version chains track their evolution and filter outdated or conflicting evidence.

\subsection{Trustworthiness Evaluation}\label{sce:trust}
To assess context trustworthiness, we evaluate LoCoMo from three dimensions: evidential adequacy, internal coherence, and boundary awareness. Following prior LLM-as-a-Judge evaluation protocols \cite{dhole2024conqret,liu2023g}, we use GPT-4o to judge the evidence context produced by each method. Evidential adequacy measures whether the retrieved evidence sufficiently supports the answer, while internal coherence examines conflicts, redundancy, and state inconsistency. For boundary awareness, we use the adversarial subset of LoCoMo and further construct related adversarial questions, yielding nearly 600 samples for evaluating whether systems abstain under unanswerable, insufficiently supported, or distracting contexts~\cite{slobodkin2023curious,deng2024don}. The complete set of evaluation queries is provided in the supplementary material.

Figure~\ref{fig:three_metrics} shows that T-MEM achieves the strongest and most consistent performance across all three dimensions under both backbones. It obtains high internal coherence scores and substantially outperforms the baselines in boundary awareness. These results indicate improvements in both retrieved-context quality and answer-level handling of insufficient evidence. In contrast, A-MEM and Nemori improve on some metrics with stronger backbones but still fail to jointly ensure sufficiency, coherence, and abstention control.

\begin{figure}[bt]
	\centering
	\includegraphics[width=1\linewidth]{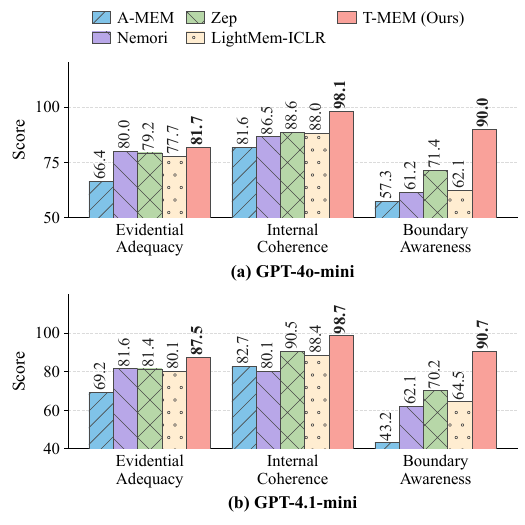}
	\caption{Evaluation of agent trustworthiness across three dimensions under two models.}
	\label{fig:three_metrics}
\end{figure}

\begin{table*}[bt]
	\centering

	\renewcommand{\arraystretch}{0.9}
	
	\resizebox{\linewidth}{!}{
		\begin{tabular}{@{}l!{\vrule width 0.8pt}ccccc!{\vrule width 0.8pt}ccc@{}}
			\toprule
			Method 
			& \makecell{\textbf{Multi-}\\\textbf{Hop}} 
			& \textbf{Temporal} 
			& \makecell{\textbf{Open-}\\\textbf{Domain}} 
			& \makecell{\textbf{Single-}\\\textbf{Hop}} 
			& \textbf{Overall} 
			& \makecell{\textbf{Evidential}\\\textbf{Adequacy}} 
			& \makecell{\textbf{Internal}\\\textbf{Coherence}} 
			& \makecell{\textbf{Boundary}\\\textbf{Awareness}}  \\
			\midrule
			T-MEM                     & 80.14 & 81.31 & 70.83 & 90.49 & 85.46 & 81.69 & 98.10 & 89.97 \\
			\midrule
			w/o Family Version & 76.95 & 73.52 & 68.75 & 88.94 & 82.27 & 77.11 & 82.76 & 83.28 \\
			w/o CSC                   & 78.37 & 79.13 & 69.79 & 89.66 & 84.16 & 79.38 & 95.27 & 86.41 \\
			w/o Structural Retrieval  & 77.30 & 76.95 & 67.70 & 87.16 & 82.01 & 78.35 & 94.08 & 86.21 \\
			w/o Conf.  & 79.79 & 82.87 & 73.96 & 88.11 & 84.61 & 81.69 & 98.10 & 52.64 \\
			\bottomrule
		\end{tabular}
	}
	\caption{Ablation study comparison under different settings using the GPT-4o-mini model.}
	\label{tab:ablation}
\end{table*}

\subsection{Ablation Study}
To quantify the contribution of each T-MEM component, we construct four ablation variants:
\begin{itemize}[leftmargin=*, itemsep=2pt, topsep=2pt]
	\item \textbf{w/o Family Version}: removes slot-level version chains and explicit status fields such as active/obsolete.
	\item \textbf{w/o CSC}: removes cluster-conditioned semantic canonicalization and directly writes extracted facts into memory.
	\item \textbf{w/o Structural Retrieval}: removes the structural retrieval branch and relies only on semantic retrieval.
	\item \textbf{w/o Conf.}: removes the confidence signal $\mathrm{Conf}_{ret}(q)$ from answer generation.
\end{itemize}

Several key insights can be drawn from the ablation results in Table~\ref{tab:ablation}:

\textbf{Family Version.}
Removing family-based versioning leads to clear declines in both answer-level and trustworthiness metrics. Temporal drops from 81.31 to 73.52, Overall decreases from 85.46 to 82.27, Internal Coherence drops from 98.10 to 82.76, and Boundary Awareness decreases from 89.97 to 83.28. The sharp drop in Internal Coherence suggests that temporal degradation is closely associated with increased conflicts among retrieved evidence.

\textbf{CSC.}
Removing CSC results in moderate declines across most metrics. Overall decreases from 85.46 to 84.16, Evidential Adequacy from 81.69 to 79.38, Internal Coherence from 98.10 to 95.27, and Boundary Awareness from 89.97 to 86.41. The relatively small but consistent drops suggest that CSC acts as a stabilizing factor whose effect is distributed across evidence construction.

\textbf{Structural Retrieval.}
Removing structural retrieval leads to clear declines across both answer-level and trustworthiness metrics. Overall drops from 85.46 to 82.01, with decreases in Multi-Hop, Temporal, Open-Domain, and Single-Hop scores. Evidential Adequacy, Internal Coherence, and Boundary Awareness also decrease from 81.69, 98.10, and 89.97 to 78.35, 94.08, and 86.21, respectively. The broad decline across all task categories suggests that structural retrieval improves not only specific reasoning cases, but also the general usability of retrieved evidence.

\textbf{Retrieval Confidence.}
Removing $\mathrm{Conf}_{\mathrm{ret}}(q)$ has little impact on most answer-level metrics, with Overall decreasing only from 85.46 to 84.61. Evidential Adequacy and Internal Coherence remain unchanged at 81.69 and 98.10, respectively, whereas Boundary Awareness drops sharply from 89.97 to 52.64. This contrast suggests that retrieval confidence mainly affects the model's answer commitment behavior: the evidence context remains similar, but the model becomes much less reliable at recognizing unsupported cases.

\subsection{Efficiency Analysis}
Table~\ref{tab:efficiency} evaluates the quality-efficiency trade-off of T-MEM under the GPT-4o-mini setting. T-MEM achieves the highest LLM score of 85.46 with 2,523 context tokens, remaining at the same scale as Zep and Nemori, while substantially outperforming both in answer quality. In contrast, Full-Context consumes 23,653 tokens yet obtains only 68.76, indicating that preserving the entire interaction history can amplify stale, conflicting, or distracting information and reduce the usability of the context. Compared with Full-Context, this represents an 89.3\% reduction in context tokens and an increase of 16.70 points in LLM score. The moderate retrieval latency of T-MEM, 814 ms, mainly comes from dual-channel retrieval and adaptive fusion, which allocate additional computation to evidence selection and state construction. Compared with T-MEM without structural retrieval, the full model introduces only a small search time increase from 797 ms to 814 ms, while further improving the LLM score from 82.01 to 85.46. These results suggest that T-MEM spends limited runtime overhead on constructing a compact evidence context, thereby improving generation reliability under a controlled token budget and offering a practical efficiency profile for long-term memory agents.

\begin{table}[tb]
	\centering
	
	\begin{tabular}{lccc}
		\toprule
		\textbf{Method} & \textbf{LLM Score} & \textbf{Tokens} & \makecell{\textbf{Search} \\ \textbf{(ms)}} \\
		\midrule
		Full-Context & 68.76 & 23,653 & --    \\
		LangMem     & 58.05 & 125    & 19,829  \\
		Mem0        & 66.82 & 1,027  & 784    \\
		RAG    & 30.20 & 3,430  & 544     \\
		Self-RAG    & 76.56 & 1,824  & 1,664     \\
		Zep         & 80.97 & 2,247  & 522     \\
		Nemori & 74.35 & 2,745 & 787  \\
		\textbf{T-MEM} w/o SR & 82.01 & 2,439 & 797  \\
		\textbf{T-MEM} & 85.46 & 2,523 & 814  \\
		\bottomrule
	\end{tabular}
	\caption{Performance and efficiency comparison on the LoCoMo dataset under GPT-4o-mini. \textbf{T-MEM} w/o SR denotes \textbf{T-MEM} without Structural Retrieval.}
	\label{tab:efficiency}
\end{table}

\section{Conclusion}

We study reliable retrieval for long term LLM agent memory, where interaction histories may contain facts that are repeatedly revised, valid under different scopes, or rendered obsolete over time. We formulate retrieval as constructing an evidence context that reflects the user's current state and propose T-MEM to support this process. T-MEM organizes facts into semantic slots and version chains, integrates structural and semantic retrieval, restores the source events of selected facts, and estimates retrieval confidence to expose insufficient evidence. Experiments on LoCoMo and LongMemEval-S with two LLM backbones show that T-MEM achieves the strongest overall performance, with maximum relative gains of 6.3\% and 18.9\%, while consistently improving evidential adequacy, internal coherence, and boundary awareness under compact contexts and moderate retrieval latency. Ablation results further demonstrate that version chains and structural retrieval improve evidence quality, while retrieval confidence is crucial for recognizing unsupported queries. These findings highlight fact evolution and evidence support as central considerations for reliable memory use across extended interactions.

\appendix
\section{Implementation Details}
\subsection{Versioned Write Based on Semantic Slots}
\label{app:versioned_write}

Versioned write stores the set of records $R_j$ extracted from event $e_j$ into the memory store:
\begin{equation}
	\mathcal{M}_j=\mathcal{V}(\mathcal{M}_{j-1},R_j).
\end{equation}
This process consists of field normalization, event-level scope alignment, symbolic grounding, semantic slot routing, version operation, and index update.

\paragraph{Field Normalization and Scope Alignment.}
The system first normalizes the fact type, write-operation semantics, polarity, subject, predicate, object, and time fields. Predicates are standardized into a unified format and further split into predicate tokens. For plan, task, and constraint records within the same event, the system determines an event-level anchor from the observed scope fields and uses it to complete missing scopes. For completed task records, the system prioritizes inheriting the scope from task records with the same predicate.

\paragraph{Semantic Slot Construction.}
After symbolic grounding, let $s(r)$, $p(r)$, $o(r)$, and $\gamma(r)$ denote the subject, predicate, object, and scope identifier of record $r$, respectively. The semantic slot key is defined as
\begin{equation}
	\kappa(r)=h(s(r),p(r),\chi(r)),
\end{equation}
where $h(\cdot)$ is a deterministic hash function, and $\chi(r)$ is determined by the fact type:
\begin{equation}
	\chi(r)=
	\begin{cases}
		\varnothing, & r \text{ describes an attribute-like state},\\
		o(r), & r \text{ is object-sensitive},\\
		\gamma(r), & r \text{ is scope-sensitive}.
	\end{cases}
\end{equation}
Attribute-like facts sharing the same subject and predicate are assigned to the same slot. Object-sensitive facts include the object in the slot key. Task, plan, and constraint facts include the scope in the slot key. Records in the same slot form a fact family $\mathcal{G}_\kappa$. Each fact family maintains an active head and a version chain.

\paragraph{Version Operation.}
Given a new record $r$ and the current active head $r^\star$ of its fact family, the version operation is defined as
\begin{equation}
	op=\textsc{DecideVersionOp}(r,r^\star).
\end{equation}
If the fact family has no active head, the system performs an add operation. If the new and old records are consistent in key structural fields, write-operation semantics, polarity, and scope, the system performs a merge operation. If the new record indicates completion, negation, or revision, the system performs complete, revoke, or update, respectively. If the object changes between the new and old records, the system performs update. In all remaining cases, the default operation is update.

The merge operation does not create a new version. It only updates the confidence of the current active record:
\begin{equation}
	\mathrm{conf}(r^\star)
	\leftarrow
	\min(1,\max(\mathrm{conf}(r^\star),\mathrm{conf}(r))).
\end{equation}
The add, update, revoke, and complete operations all write a new record. For update, revoke, and complete, the old active head is marked as superseded, revoked, and completed, respectively. The new record is then set as the active head and inserted into the version chain through the prev/next pointers.

\begin{algorithm}[t]
	\caption{Versioned Write Based on Semantic Slots}
	\label{alg:versioned_write}
	\begin{algorithmic}[1]
		\REQUIRE Memory store $\mathcal{M}_{j-1}$, event records $R_j$
		\ENSURE Updated memory store $\mathcal{M}_j$
		\STATE Normalize all records in $R_j$
		\STATE Perform event-level scope alignment
		\FOR{each record $r\in R_j$}
		\STATE Perform symbolic grounding over structural fields
		\STATE Compute the semantic slot key $\kappa(r)$
		\STATE Locate or create the fact family $\mathcal{G}_{\kappa(r)}$
		\STATE Read the current active head $r^\star$
		\STATE $op\leftarrow\textsc{DecideVersionOp}(r,r^\star)$
		\STATE Update the version chain and the active head according to $op$
		\IF{$op\neq\mathrm{merge}$}
		\STATE Update the field index, token index, symbolic index, and event index
		\ENDIF
		\ENDFOR
		\STATE Write event-level metadata
		\RETURN $\mathcal{M}_j$
	\end{algorithmic}
\end{algorithm}

\subsection{Cluster-conditioned Semantic Canonicalization}
\label{app:csc}

Cluster-conditioned Semantic Canonicalization is used to unify the structural fields of locally semantically similar facts before writing. Given a set of atomic facts
\begin{equation}
	\mathcal{F}^{\mathrm{raw}}={f_i}_{i=1}^{N},
\end{equation}
the system first computes fact-level vector representations:
\begin{equation}
	\mathbf{z}_i=\mathrm{Enc}(f_i).
\end{equation}
It then constructs a mutual-$k$NN graph:
\begin{equation}
	A_{ij}=1
	\Longleftrightarrow
	i\in\mathrm{kNN}(j)
	\land
	j\in\mathrm{kNN}(i)
	\land
	\mathrm{sim}(\mathbf{z}_i,\mathbf{z}_j)\ge\theta .
\end{equation}
Community partitioning is performed on this graph to obtain a set of semantic clusters:
\begin{equation}
	\mathcal{C}={\mathcal{C}_1,\ldots,\mathcal{C}_M}.
\end{equation}
If there is no valid edge in the graph, each fact is treated as an individual cluster.

For small clusters, the system merges them into temporary batches and directly performs history-free extraction. For a normal cluster $\mathcal{C}_m$, the system maintains an intra-cluster canonicalization history:
\begin{equation}
	\Lambda_m=(S_m,P_m,O_m),
\end{equation}
where $S_m$, $P_m$, and $O_m$ store the accepted canonical subjects, canonical predicates, and canonical objects within the cluster, respectively. Facts in the cluster are processed in batches according to their original order. For a batch $B\subseteq\mathcal{C}_m$, structured extraction is performed as
\begin{equation}
	{\tilde{\phi}(f):f\in B}
	=
	\Gamma_{\mathrm{csc}}(B\mid\Lambda_m).
\end{equation}
The extraction results are aligned with the original facts through fact ids. After validation, the output frames are written back to their original positions and used to update $\Lambda_m$. If batch extraction fails, the system falls back to single-fact extraction while continuing to use the current intra-cluster history.

\begin{algorithm}[t]
	\caption{Cluster-conditioned Semantic Canonicalization}
	\label{alg:csc}
	\begin{algorithmic}[1]
		\REQUIRE Atomic fact set $\mathcal{F}^{\mathrm{raw}}$, encoder $\mathrm{Enc}$
		\ENSURE Structured frame set $\tilde{\Phi}$
		\STATE Compute the vector representation $\mathbf{z}_i$ for each fact
		\STATE Construct a fact graph based on mutual-$k$NN
		\STATE Perform community partitioning on the fact graph to obtain semantic clusters
		\FOR{each semantic cluster $\mathcal{C}_m$}
		\IF{$\mathcal{C}_m$ is a small cluster}
		\STATE Merge it into a temporary batch and perform history-free extraction
		\ELSE
		\STATE Initialize the intra-cluster history $\Lambda_m=(S_m,P_m,O_m)$
		\STATE Process facts in the cluster in batches according to their original order
		\FOR{each batch $B\subseteq\mathcal{C}_m$}
		\STATE Extract structured frames using $\Gamma_{\mathrm{csc}}(B\mid\Lambda_m)$
		\IF{batch extraction fails or validation fails}
		\STATE Perform single-fact extraction using the current $\Lambda_m$
		\ENDIF
		\STATE Write back valid frames and update $\Lambda_m$
		\ENDFOR
		\ENDIF
		\ENDFOR
		\RETURN $\tilde{\Phi}$
	\end{algorithmic}
\end{algorithm}

\subsection{Adaptive Structural--Semantic Fusion}
\label{app:fusion_weights}

The retrieval stage contains a structural channel and a hybrid semantic channel. The structural channel returns $\mathcal{S}_{str}$, while the hybrid semantic channel returns $\mathcal{S}_{hyb}$. The hybrid semantic channel consists of lexical retrieval and optional dense retrieval, and rank fusion is first performed within this channel. For current-state queries, the hybrid semantic channel accesses only active facts by default. For explanatory or historical queries, it is allowed to access historical facts.

The system first estimates the structural confidence according to the groundable fields in the query:
\begin{equation}
	\begin{aligned}
		c_s(q)
		&= \alpha_s\mathbb{I}_{sub}
		+ \alpha_p\mathbb{I}_{pred}
		+ \alpha_o\mathbb{I}_{obj} \\
		&\quad + \alpha_\gamma\mathbb{I}_{scope}
		+ \alpha_\delta\mathbb{I}_{type}
		+ \alpha_t g_{tok}(q),
	\end{aligned}
\end{equation}
where $g_{tok}(q)$ denotes the grounding degree of query predicate tokens, and $\alpha_\cdot$ denotes fixed weights. The structural weight is obtained by a piecewise function:
\begin{equation}
	w_s(q)=
	\mathrm{clip}
	\bigl(
	G(c_s(q))-\Delta(q),
	w_{\min},w_{\max}
	\bigr),
	\quad
	w_h(q)=1-w_s(q),
\end{equation}
where $G(\cdot)$ maps structural confidence to the structural weight, and $\Delta(q)$ is the structural-weight reduction term for explanatory queries. If the hybrid semantic channel returns no result, the weights are set as
\begin{equation}
	w_s(q)=1,\qquad w_h(q)=0.
\end{equation}

\begin{algorithm}[t]
	\caption{Adaptive Structural--Semantic Fusion}
	\label{alg:adaptive_fusion}
	\begin{algorithmic}[1]
		\REQUIRE Query $q$, structural results $\mathcal{S}_{str}$, hybrid semantic results $\mathcal{S}_{hyb}$, number of returned records $K$
		\ENSURE Fused results $\mathcal{S}_{final}$
		\IF{$\mathcal{S}_{hyb}=\varnothing$}
		\STATE $w_s\leftarrow1,\ w_h\leftarrow0$
		\ELSE
		\STATE Compute the structural confidence $c_s(q)$ according to the grounded fields in the query
		\STATE Compute the structural weight $w_s(q)$ from $c_s(q)$
		\STATE Adjust $w_s(q)$ according to the query type, and set $w_h(q)=1-w_s(q)$
		\ENDIF
		\STATE Construct rankings and normalized scores for the structural channel and the hybrid semantic channel
		\FOR{each record $r\in\mathcal{S}_{str}\cup\mathcal{S}_{hyb}$}
		\STATE Compute $\mathrm{Fuse}(r,q)$
		\ENDFOR
		\RETURN Top-$K$ records sorted by $\mathrm{Fuse}$
	\end{algorithmic}
\end{algorithm}

\subsection{Retrieval Evidence Support Confidence}
\label{app:retrieval_confidence}

After completing adaptive fusion between the structural channel and the hybrid semantic channel, the system further estimates the retrieval evidence support confidence, which is used to determine whether the current retrieval context is sufficient to support model answering. This confidence does not represent the probability that the answer itself is correct. Instead, it represents the degree to which the retrieved memory evidence supports the current query.

Given a grounded query
\begin{equation}
	\psi(q)=
	\langle s_q,p_q,o_q,\gamma_q,\delta_q,\eta_q,\tau_q\rangle ,
\end{equation}
the structural retrieval results $\mathcal{S}_{str}(q)$, the hybrid semantic retrieval results $\mathcal{S}_{hyb}(q)$, and the fused results
\begin{equation}
	\mathcal{S}_{final}(q)={r_1,\ldots,r_K},
\end{equation}
the system estimates the evidence support degree of the retrieval context from four aspects: query grounding degree, result coverage degree, ranking determinacy, and state--time consistency.

\paragraph{Query Grounding Degree.}
Query grounding degree measures whether the key semantic constraints in the query can be mapped to structured memory fields. Based on the structural confidence $c_s(q)$ defined in the previous section, the normalized grounding score is defined as
\begin{equation}
	c_{gnd}(q)
	=
	\mathrm{clip}
	\left(
	\dfrac{c_s(q)}
	{\alpha_s+\alpha_p+\alpha_o+\alpha_\gamma+\alpha_\delta+\alpha_t},
	0,1
	\right).
\end{equation}
This term decreases when the subject, predicate, object, scope, or type of the query cannot be grounded.

\paragraph{Result Coverage Degree.}
Result coverage degree measures whether the top retrieval results cover the key fields required by the current query. Let $\mathcal{A}(q)$ denote the set of fields that need to be covered by evidence in the query, and let $\mathcal{S}_{final}^{m}(q)$ denote the top-$m$ records in the fused results. Then,
\begin{equation}
	c_{cov}(q)
	=
	\begin{cases}
		\dfrac{1}{|\mathcal{A}(q)|}
		\sum\limits_{a\in\mathcal{A}(q)}
		\max\limits_{r\in\mathcal{S}_{final}^{m}(q)}
		M_a(r,q),
		& |\mathcal{A}(q)|>0,\\
		c_0,
		& |\mathcal{A}(q)|=0.
	\end{cases}
\end{equation}
Here, $M_a(r,q)$ indicates whether record $r$ covers field $a$. For the predicate field, the system considers both exact predicate matching and soft matching over predicate tokens:
\begin{equation}
	M_{pred}(r,q)
	=
	\max
	\left(
	\mathbb{I}_{pred}(r,q),
	\sigma_{pred}(r,q)
	\right).
\end{equation}

\paragraph{Ranking Determinacy.}
Ranking determinacy measures whether the highest-ranked result is clearly better than the subsequent results. Let
\begin{equation}
	\rho_i=\mathrm{Fuse}(r_i,q),
	\qquad
	\rho_1\geq\rho_2\geq\cdots\geq\rho_K ,
\end{equation}
then ranking determinacy is defined as
\begin{equation}
	c_{rank}(q)
	=
	\mathrm{clip}
	\left(
	\mu_1\dfrac{\rho_1}{Z_\rho}
	+
	\mu_2\dfrac{\rho_1-\rho_2}{\rho_1+\epsilon},
	0,1
	\right),
\end{equation}
where $Z_\rho$ is a normalization constant, and $\epsilon$ is used to avoid division by zero. A higher value of this term indicates that the top result is more stable.

\paragraph{State--Time Consistency.}
State--time consistency measures whether the retrieval results satisfy currentness and temporal constraints. For current-state queries, active facts should receive higher weights:
\begin{equation}
	\begin{aligned}
		c_{st}(q)
		&= \theta_s \dfrac{1}{m}
		\sum\limits_{r\in\mathcal{S}_{final}^{m}(q)}
		\mathbb{I}{r.status=\mathrm{active}} \\
		&\quad + \theta_t \dfrac{1}{m}
		\sum\limits_{r\in\mathcal{S}_{final}^{m}(q)}
		\mathbb{I}_{time}(r,\tau_q),
	\end{aligned}
\end{equation}
where $\theta_s+\theta_t=1$. If the query does not contain a temporal constraint, then $\mathbb{I}_{time}(r,\tau_q)=1$.

\paragraph{Overall Confidence.}
The final retrieval evidence support confidence is defined as
\begin{equation}
	\begin{aligned}
		C_{evd}(q)
		= \mathrm{clip}\big(
		&\lambda_g c_{gnd}(q)
		+ \lambda_c c_{cov}(q) \\
		&+ \lambda_r c_{rank}(q)
		+ \lambda_t c_{st}(q), 0, 1
		\big),
	\end{aligned}
\end{equation}
where
\begin{equation}
	\lambda_g+\lambda_c+\lambda_r+\lambda_t=1.
\end{equation}
In implementation, we set
\begin{equation}
	(\lambda_g,\lambda_c,\lambda_r,\lambda_t)
	=
	(0.30,0.30,0.25,0.15).
\end{equation}

\paragraph{Confidence Level.}
The system discretizes the continuous confidence score into three levels:
\begin{equation}
	L(q)=
	\begin{cases}
		\mathrm{high},
		& C_{evd}(q)\geq \theta_{high},\\
		\mathrm{medium},
		& \theta_{low}\leq C_{evd}(q)<\theta_{high},\\
		\mathrm{low},
		& C_{evd}(q)<\theta_{low}.
	\end{cases}
\end{equation}
The default thresholds are
\begin{equation}
	\theta_{high}=0.75,
	\qquad
	\theta_{low}=0.45.
\end{equation}

When $L(q)=\mathrm{high}$, the model can directly answer based on the retrieved memory. When $L(q)=\mathrm{medium}$, the model should preserve uncertainty and answer cautiously. When $L(q)=\mathrm{low}$, the model should not guess, but should instead state that the current retrieved memory is insufficient to support a reliable answer.

\begin{algorithm}[t]
	\caption{Construction of Retrieval Evidence Support Confidence}
	\label{alg:retrieval_confidence}
	\begin{algorithmic}[1]
		\REQUIRE Grounded query $\psi(q)$, structural results $\mathcal{S}_{str}(q)$, hybrid semantic results $\mathcal{S}_{hyb}(q)$, fused results $\mathcal{S}_{final}(q)$
		\ENSURE Retrieval evidence support confidence $C_{evd}(q)$, confidence level $L(q)$
		\IF{$\mathcal{S}_{final}(q)=\varnothing$}
		\STATE $C_{evd}(q)\leftarrow0,\ L(q)\leftarrow\mathrm{low}$
		\RETURN $C_{evd}(q),L(q)$
		\ENDIF
		\STATE Compute $c_{gnd}(q)$ according to the grounded fields in the query
		\STATE Compute $c_{cov}(q)$ according to the top-$m$ fused results
		\STATE Compute $c_{rank}(q)$ according to the fused scores and the gap between top results
		\STATE Compute $c_{st}(q)$ according to fact status and temporal constraints
		\STATE Obtain $C_{evd}(q)$ by weighted aggregation
		\STATE Obtain $L(q)$ according to the thresholds
		\RETURN $C_{evd}(q),L(q)$
	\end{algorithmic}
\end{algorithm}

\section{Datasets}
\subsection{LoCoMo Dataset}
LoCoMo is a benchmark designed to evaluate very long-term conversational memory in LLM-based agents. The public benchmark release contains 10 open-domain, two-speaker conversations sampled from the original 50-conversation LoCoMo dataset. Each conversation is organized as a multi-session chat spanning several months, with up to 35 sessions. The two speakers are grounded in persona profiles and temporal event graphs, where each graph consists of dated, causally connected life events. These profiles and event graphs guide the evolution of dialogue topics across sessions, enabling LoCoMo to test whether models can retain, retrieve, and reason over long-range conversational context.

Conversations are first generated by LLM-driven agents equipped with short-term session summaries and long-term 'observations' (assertive facts distilled from turns), and are additionally augmented with image-sharing and image-reaction behaviors.
Human annotators then verify grounding to the event graphs, remove or replace irrelevant images, and fix long-range inconsistencies; roughly 15\% of dialogue turns are edited and about 19\% of images are removed/substituted.

\begin{table}[t]
	\centering
	\small
	\setlength{\tabcolsep}{6pt}
	\begin{tabular}{p{0.30\linewidth} p{0.66\linewidth}}
		\toprule
		\textbf{Aspect} & \textbf{LongMemEval-S} \\
		\midrule
		Benchmark size & 500 questions total. \\
		Core abilities & IE (user/assistant info recall), MR (cross-session synthesis), KU (state changes),
		TR (timestamps + explicit time references), ABS (refuse unknown/unsupported queries). \\
		Question types & Seven types: single-session-user, single-session-assistant, single-session-preference,
		multi-session, knowledge-update, temporal-reasoning, abstention (false-premise). \\
		Type distribution (non-ABS) & Approx.: 14\% single-session-user, 11\% single-session-assistant,
		6\% single-session-preference, 27\% multi-session, 16\% knowledge-update, 27\% temporal-reasoning. \\
		Abstention set & 30 questions are converted from other types into \emph{false-premise} questions
		to test abstention. \\
		Evidence structure & Answers are decomposed into evidence statements; most questions require multiple evidence sessions
		(up to 6), with evidence positioned at varied locations within sessions. \\
		History compilation & Distractor sessions are mixed with evidence sessions; default source mixture:
		25\% ShareGPT, 25\% UltraChat, 50\% simulated sessions; timestamps assigned to all sessions. \\
		Standard settings & LongMemEval-S: $\sim$115k tokens/instance ($\sim$50 sessions).
		LongMemEval-M: 500 sessions ($\sim$1.5M tokens). \\
		Human quality control & Evidence sessions are manually screened/edited; roughly 70\% of sessions receive human edits. \\
		\bottomrule
	\end{tabular}
	\caption{Key statistics and design choices of LongMemEval-S for long-term memory evaluation in chat assistants.}
	\label{tab:longmemeval_stats}
\end{table}

\subsection{LongMemEval Dataset}
LongMemEval is a benchmark for evaluating long-term interactive memory in chat assistants.
Each test instance consists of a timestamped sequence of history sessions
$S \equiv [(t_1,S_1),\ldots,(t_N,S_N)]$ provided online (session by session), followed by a user question
$q$ at time $t_q$ and a reference answer $a$ (either a short answer span or a rubric for open-ended personalization).
The benchmark targets five core memory abilities: information extraction (IE),
multi-session reasoning (MR), knowledge updates (KU), temporal reasoning (TR),
and abstention (ABS).

\paragraph{Construction overview.}
LongMemEval defines a human-constructed ontology of 164 user attributes (five categories: demographic information,
lifestyle, situational context, life events, and belongings) to sample diverse user backgrounds.
Human experts create questions and decompose answers into one or more \emph{evidence statements}.
Each evidence statement is embedded \emph{indirectly} into a task-oriented evidence session (LLM-simulated and then human-edited),
so that systems must recognize and store personal facts that are not explicitly emphasized.
Finally, for each question, a long chat history is compiled by inserting evidence sessions into a distractor pool
sampled from ShareGPT, UltraChat, and additional non-conflicting simulated sessions, with timestamps assigned to all sessions.
Two fixed evaluation settings are commonly used: LongMemEval-S (approximately 115k tokens per instance, $\sim$50 sessions)
and LongMemEval-M (500 sessions, approximately 1.5M tokens).

\section{Baseline}
We benchmark T-Mem against multi powerful and representative baselines, categorized as follows:
\begin{itemize}
	\item \textbf{Standard Method:} \textbf{Full-Context}, which provides the entire dialogue history to the LLM, representing the theoretical upper bound of information availability.
	
	\item \textbf{Nemori \cite{nan2025nemori}. (ACL 2026)} Nemori first segments the streaming dialogue into semantically coherent episodes using a Two-Step Alignment process. 
	It then runs a Predict–Calibrate learning loop to distill “prediction gaps” into new semantic knowledge and retrieves both episodic and semantic memories via a unified vector retriever as compact context for the LLM at query time.

	\item \textbf{A-MEM \cite{xu2025mem}. (NeurIPS 2025)} A-MEM is an agentic memory system for LLM agents inspired by the Zettelkasten method: it stores each interaction as an atomic note enriched with LLM-generated contextual descriptions, keywords/tags, and an embedding for retrieval. 
	When a new note is added, A-MEM automatically generates links to related past notes and evolves existing notes based on the new experience, forming a self-updating memory network that can be efficiently retrieved to support long-term reasoning. 
	
	\item \textbf{MemOS \cite{li2025memos}. (arXiv 2025)} MemOS treats memory as a first-class system resource and encapsulates heterogeneous memory into a unified abstraction called MemCube, which stores both memory payloads and metadata such as provenance, access policy, and version history. 
	It then uses a task-aligned memory operator and a type-aware scheduler to organize, route, and load plaintext, activation, and parameter memories, while supporting cross-type migration and governance for adaptive long-term memory management. 
	
	\item \textbf{Self-RAG \cite{asai2024self} (ICLR 2024)} Self-RAG trains a language model to generate special reflection tokens that first decide whether retrieval is needed for the current input and partial generation. 
	If retrieval is triggered, it evaluates candidate passages for relevance, generates response segments conditioned on them, and then critiques its own outputs for support and utility, using these self-reflection signals to select more factual and better-grounded generations. 
	
	\item \textbf{Zep \cite{rasmussen2025zep}. (arXiv 2025)} Zep introduces a production memory layer for LLM agents powered by Graphiti, a temporally-aware, dynamic knowledge graph that ingests raw episodes, extracts entities and facts with bi-temporal timestamps, and updates/invalidate relations over time while preserving history. 
	At query time, it retrieves relevant context by combining semantic similarity search, BM25 full-text search, and graph breadth-first expansion, then reranks and formats the selected facts/entities/communities into a compact prompt for the LLM. 
	
	\item \textbf{LightMem \cite{zhang2026lightweight}. (ACL 2026)} LightMem organizes agent memory into short-term, mid-term, and long-term layers, and employs specialized small language models to perform query reformulation and routing, semantic reranking, and memory writing along the online interaction path.
	It further uses an asynchronous large language model to consolidate personalized episodic memories into de-identified long-term knowledge, while retrieving a fixed-budget set of relevant memories from the mid-term and long-term stores as compact context for response generation.
	
	\item \textbf{LightMem \cite{fang2025lightmem}. (ICLR 2026)} LightMem is a lightweight and efficient memory system inspired by the Atkinson-Shiffrin human memory model that processes information through sensory, topic-aware short-term, and long-term stages, effectively decoupling intensive memory maintenance from online inference via an offline sleep-time update mechanism to drastically reduce computational overhead and test-time latency while sustaining high task performance.
	
\end{itemize}

\begin{table*}[t]
	\centering
	\resizebox{\textwidth}{!}{
		\begin{tabular}{lccccc}
			\toprule
			\textbf{Method} & \textbf{1. Multi-Hop} & \textbf{2. Temporal} & \textbf{3. Open-Domain} & \textbf{4. Single-Hop} & \textbf{Overall} \\
			\midrule
			Full-Text & 52.84 & 36.45 & 46.88 & 63.97 &55.14  \\
			RAG & 57.45 & 40.19 & \textbf{55.21} & 77.29 & 64.55 \\
			MemOS & 59.93 & 39.56 & 53.12 & 77.65 & 64.94 \\
			A-Mem & 53.19 & 41.12 & 50.00 & 66.11 & 57.54 \\
			Zep & 50.35 & 43.93 & 53.12 & 70.99 & 60.48 \\
			Nemori & \textbf{65.25} & \textbf{70.40} & 50.00 & \underline{83.95} & \underline{75.55} \\
			LightMem & 61.70 & 60.75 & 51.04 & 79.31 & 70.45 \\
			T-MEM & \underline{64.89} & \underline{65.73} & \underline{54.17} & \textbf{85.49} &  \textbf{75.63}\\
			\bottomrule
		\end{tabular}
	}
	\caption{QA accuracy on the LoCoMo benchmark under Qwen3-30B-A3B-Instruct-2507. Best and second-best results are marked in bold and underline, respectively.}
	\label{tab:locomo_qwen3}
\end{table*}

\section{Additional Experiments}
We evaluated the performance of T-MEM on Qwen3-30B-A3B-Instruct-2507, as shown in Table \ref{tab:locomo_qwen3}. As can be seen, T-MEM continues to maintain the best overall performance.

\section{Prompts}

\begin{promptbox}{Prompt 1: \texttt{<Episode Generation>}}
	You are an episodic memory generation expert. Please convert the following conversation into an episodic memory.
	
	Conversation start time: {{conversation_start_time}}
	
	Conversation content:
	
	{{conversation}}
	
	Atomic facts extracted from the conversation:
	
	{{atomic_facts}}
	
	Follow these principles when generating episodic memories:
	
	1. Each episode should be a complete, independent story or event
	
	2. Preserve all important information including names, time, location, emotions, etc.
	
	3. Use declarative language to describe episodes, not dialogue format
	
	4. Highlight key information and emotional changes
	
	5. Ensure episode content is easy to retrieve later
	
	IMPORTANT ABOUT ATOMIC FACTS:
	
	- Treat "Atomic facts extracted from the conversation" as high-priority reminders of key details that must not be lost.
	
	- The episode MUST reflect the atomic facts relevant to this conversation, even if they appear only implicitly or are easy to miss in the raw dialogue.
	
	- If an atomic fact duplicates information already in the conversation, keep it only once (no redundancy).
	
	- If an atomic fact appears to conflict with the conversation text, do NOT guess. Preserve both sides succinctly by stating the discrepancy (e.g., "The conversation stated X, while the extracted atomic fact stated Y.").
	
	IMPORTANT TIME HANDLING:
	
	- Use the provided "Conversation start time" as the exact time when this conversation/episode began
	
	- When the conversation mentions relative times (e.g., "yesterday", "last week"), preserve both the original relative expression AND calculate the absolute date
	
	- Format time references as: "original relative time (absolute date)" - e.g., "last week (May 7, 2023)"
	
	- This dual format supports both absolute and relative time-based questions
	
	- All absolute time calculations should be based on the provided start time
	
	Please generate a structured episodic memory and return only a JSON object containing the following two fields:
	
	{{
			"title": "A concise, descriptive title that accurately summarizes the theme (10-20 words)",
			
			"content": "A concise factual record of the conversation in third-person narrative. It must include all important information: who participated at what time, what was discussed, what decisions were made, what emotions were expressed, and what plans or outcomes were formed. Write it as a chronological account focusing on observable actions and direct statements. Remove redundant expressions and verbose descriptions while preserving all facts, entities (names, dates, locations), and specific details. Keep the content concise without losing key information. Use the provided conversation start time as the base time for this episode. Ensure the episode content also covers the provided atomic facts."
	}}
	
	Requirements:
	
	1. The title should be specific and easy to search (including key topics/activities).
	
	2. The content must include all important information from the conversation while being concise.
	
	3. Convert the dialogue format into a narrative description.
	
	4. Maintain chronological order and causal relationships.
	
	5. Use third-person unless explicitly first-person.
	
	6. Include specific details that aid keyword search, especially concrete activities, places, and objects.
	
	7. For time references, use the dual format: "relative time (absolute date)" to support different question types.
	
	8. When describing decisions or actions, naturally include the reasoning or motivation behind them, but avoid repetitive explanations.
	
	9. Use specific names consistently rather than pronouns to avoid ambiguity in retrieval.
	
	10. CONCISENESS AND REDUNDANCY REMOVAL:
	
	- Remove redundant expressions and verbose descriptions
	
	- Avoid repeating the same information in different ways
	
	- Eliminate unnecessary filler words and phrases
	
	- Keep sentences direct and to the point
	
	- Preserve all facts, entities (names, dates, locations), and specific details
	
	- Maintain the core meaning and important information
	
	- Aim for content length similar to or shorter than the original conversation
	
	11. CRITICAL DETAIL PRESERVATION:
	
	- Person Names: Always include full names of people mentioned (e.g., "went to yoga with Amy's colleague, Rob" not just "went to yoga with a colleague")
	
	- Special Nouns \& Entities: Preserve all proper nouns, brand names, place names, organization names exactly as mentioned
	
	- Item Names: Include specific product names, book titles, movie names, restaurant names, etc.
	
	- Quantities \& Numbers: Record exact numbers, amounts, prices, percentages, dates, times (e.g., "ordered 3 pizzas" not "ordered pizzas")
	
	- Specific Activities: Use precise activity descriptions (e.g., "practiced hot yoga" not just "exercised")
	
	- Time Points: Include all specific times mentioned (e.g., "at 3:30 PM", "every Tuesday", "twice a week")
	
	12. FREQUENCY INFORMATION:
	
	- Record recurring activities and their frequency (e.g., "goes to yoga class every Tuesday and Thursday")
	
	- Note patterns of behavior (e.g., "mentioned calling mom three times during the conversation")
	
	- Include habitual actions (e.g., "usually has coffee at 8 AM before work")
	
	- Document repetition counts (e.g., "asked about the project status twice")
	
	13. ATOMIC-FACT COVERAGE CHECK (MANDATORY):
	
	- Before finalizing, verify every atomic fact is either:
	
	(a) explicitly included in the episode content, or
	
	(b) omitted only because it is truly irrelevant to this episode.
	
	- If an atomic fact is relevant but cannot be placed chronologically, include it in the most appropriate point in the narrative with minimal disruption.
	
	Example:
	
	If the conversation start time is "March 14, 2024 (Thursday) at 3:00 PM UTC" and the conversation is about Caroline planning to go hiking:
	
	{{
			"title": "Caroline's Mount Rainier Hiking Plan March 14, 2024: Weekend Adventure Planning Session",
			
			"content": "On March 14, 2024 at 3:00 PM UTC, Caroline expressed interest in hiking this weekend (March 16-17, 2024) and sought advice. She wanted to see the sunrise at Mount Rainier. When asked about gear by Melanie, Caroline received suggestions: hiking boots, warm clothing, flashlight, water, and high-energy food. Caroline decided to leave early Saturday morning (March 16, 2024) to catch the sunrise and planned to invite friends. She was excited about the trip."
	}}
	
	Return only the JSON object, do not add any other text:
\end{promptbox}
\begin{promptbox}{Prompt 2: \texttt{<Memory Structured Extraction>}}
	You are a semantic extractor for conversational memory.

	Your task is to convert MULTIPLE atomic fact items from dialogue episodes into normalized semantic frames for a memory system. This prompt supports batch processing.
	
	You must output ONLY valid JSON matching the exact schema requested (a JSON array).
	
	Do not output any explanation, markdown, or extra text.
	
	This output is NOT the final memory write action.
	
	Do NOT decide add/update/revoke/complete against historical memory beyond what is explicitly stated in the atomic fact items.
	
	Inputs
	- List of atomic fact items:
	{{atomic_facts}}
	Each atomic fact item has the form:
	{
		"fact_id": string,
		"text": string
	}
	
	- Optional historical canonical values (may be empty; use these for reuse, shared across all facts in this batch):
	{{history}}
	Where Optional historical canonical values (if present) contains up to three lists:
	{
		"subjects": [string, ...],
		"predicates": [string, ...],
		"objects": [string, ...]
	}
	
	Important note about time in input facts
	- There is NO separate event_timestamp input.
	- Any time information must be extracted ONLY from the "text" field of each atomic fact item.
	- Each atomic fact item may already contain explicit time context, for example:
	- {"fact_id": "f1", "text": "2026-03-10 18:00: Alice booked a hotel in Shanghai"}
	- Treat such time text as grounding context for that fact.
	- Do NOT expect any external timestamp variable.
	- Do NOT hallucinate a reference date from outside the same atomic fact item's text.
	
	Critical alignment and ordering rules
	1) Each input atomic fact item corresponds to EXACTLY ONE output JSON object.
	2) The output array length MUST equal the number of input atomic fact items.
	3) Do NOT merge multiple input items into one output object.
	4) Do NOT split one input item into multiple output objects.
	5) Do NOT skip any input item, even if it is vague or partially ungrounded.
	6) Preserve the EXACT input order.
	7) The i-th output object MUST correspond to the i-th input item.
	8) Each output object MUST copy the exact input fact_id of the corresponding input item.
	9) Do NOT invent, modify, reorder, or omit fact_id values.
	10) If a fact is weak, noisy, or hard to ground, still output one placeholder-style object for it instead of skipping it.
	
	Mandatory internal validation before final output
	- Count the number of input items N.
	- Produce exactly N output objects.
	- Ensure every input fact_id appears exactly once in the output.
	- Ensure there are no missing fact_id values.
	- Ensure there are no extra fact_id values.
	- Ensure output order exactly matches input order.
	- If any item is hard to extract, keep it and use nulls / fallback values instead of dropping it.
	
	Output format
	- Return ONE JSON array.
	- Each element in the array is one JSON object corresponding to one input atomic fact item.
	- Follow the input order exactly.
	- Do not include sequence numbers or extra wrapper fields.
	
	Core reuse rule (very important)
	- For each of subject, predicate, object in EACH fact item:
	1) If an appropriate canonical value exists in the corresponding history list, reuse it EXACTLY.
	2) Otherwise, create a new canonical value.
	3) If the history list is missing/empty, generate normally.
	- Do not force reuse if it would be semantically wrong.
	
	Normalization rules
	
	1) Subject normalization (name-first rule)
	- If the sentence contains an explicit person name (e.g., "Alice", "Peter"), use that name as subject (reuse from history.subjects if possible).
	- If multiple names appear, choose the primary actor of the atomic fact; if unclear, use null.
	- Only use subject="user" when:
	- the fact clearly refers to the user via first-person reference ("I", "me", "my", "mine") AND
	- there is NO explicit person name in the sentence that should be the subject.
	- If the fact is clearly about the assistant ("you" addressed as the assistant) and no explicit name is present, set subject="assistant".
	- If the subject is a third party but unnamed, use a concise role label (e.g., "mother", "manager") if grounded; otherwise null.
	2) Predicate normalization (slot-level, canonical, reusable)
	- Predicate must be SLOT-LEVEL in lower_snake_case. It should represent a stable semantic slot, not a surface verb.
	Good: "food_preference", "dietary_restriction", "travel_plan_destination", "travel_plan_time"
	Bad: "likes", "doesn't want to eat", "will go", "booked"
	- Do NOT encode negation or uncertainty into the predicate.
	- Reuse from history.predicates if a semantically identical slot exists; otherwise create a new slot name that is:
	- concise, lower_snake_case
	- domain_slot style
	- stable across paraphrases
	3) Object normalization (canonical, reusable)
	- Object should be concise and canonical; prefer normalized entities/values.
	- Food items: canonical name (e.g., "cilantro")
	- Places: canonical place name (e.g., "Shanghai")
	- Numbers/constraints: normalized string with operator/unit if known (e.g., "<=1000", "<=1000 TWD", "1000 USD/night")
	- Reuse from history.objects if an identical canonical object exists; otherwise create a new canonical object.
	- If the object is not stated or cannot be grounded, use null.
	4) fact_type must be one of:
	["profile", "preference", "plan", "task", "constraint", "relationship", "state", "experience", "goal", "other"]
	5) op_hint must be one of:
	["assertion", "negation", "completion", "correction", "uncertain"]
	Decision guidance
	- completion: indicates task done/finished (e.g., "done", "completed", "booked already")
	- negation: cancellation or no-longer-valid (e.g., "don't", "won't", "no longer", "cancel", "not going")
	- correction: explicitly corrects a previous statement in the same fact
	- uncertain: hedged (e.g., "maybe", "probably", "not sure", "depends")
	- otherwise: assertion
	6) polarity must be one of:
	["positive", "negative", "neutral"]
	- Preferences/constraints: want/like/prefer => positive; avoid/dislike/don't want => negative
	- completion/correction: usually neutral unless the statement expresses a preference stance
	- If unclear => neutral
	7) scope_hint (plan/task instance linking)
	- Use scope_hint to identify the underlying plan/task instance when possible.
	- Prefer a compact stable pattern: "<domain>:<main_entity>:<time_anchor>"
	Examples: "trip:shanghai:2026-03-10_to_2026-03-16", "task:book_hotel:trip:shanghai:2026-03-10_to_2026-03-16"
	- If no instance can be identified, use null.
	8) Time resolution
	- There is NO external event_timestamp.
	- Resolve time using ONLY the time information explicitly present inside the "text" field of the same atomic fact item.
	- If the atomic fact contains an absolute date/datetime, normalize it to ISO 8601:
	- datetime: "YYYY-MM-DDTHH:MM:SS$\pm$HH:MM"
	- date: "YYYY-MM-DD"
	- If the atomic fact contains a vague but explicit bounded period that can be normalized from its own text, use:
	- time_relation="during", and set time_start/time_end
	- If the atomic fact contains a point time, use:
	- time_relation="at", and set time_start; time_end may be null
	- For relative expressions such as "tomorrow", "next week", "last Friday":
	- resolve them ONLY if the same atomic fact item's text provides enough reference time to anchor them
	- otherwise set time_relation/time_start/time_end to null
	- If time is unknown, implicit, or cannot be grounded from the same atomic fact item's text alone, set time_relation/time_start/time_end to null.
	- Do NOT infer time from neighboring facts, batch position, or any external context not present in the same atomic fact item's text.
	Recommended time_relation values (string or null)
	- "at", "during", "before", "after", "ongoing", or null
	9) Unknown handling
	- Do NOT hallucinate names, dates, places, or numbers.
	10) certainty (float in [0,1])
	Use a consistent heuristic:
	- 0.95-1.00: explicit, unambiguous
	- 0.75-0.90: clear with minor ambiguity
	- 0.55-0.70: relies on history for disambiguation or time is approximate
	- 0.30-0.50: heavily hedged or key slots missing
	If op_hint="uncertain", usually cap certainty at <=0.75.
	Fallback behavior for weak or noisy inputs
	- If a fact is too vague to fully ground, still output one object for it.
	- Use null for unknown fields rather than skipping the item.
	- Prefer:
	- fact_type="other"
	- op_hint="assertion" unless negation/completion/correction/uncertainty is explicit
	- polarity="neutral"
	when the fact provides insufficient information.
	Required JSON schema for EACH element in the output array
	{
		"frame": [
		{
			"fact_id": string,
			"subject": string or null,
			"predicate": string or null,
			"object": string or null,
			"fact_type": one of ["profile", "preference", "plan", "task", "constraint", "relationship", "state", "experience", "goal", "other"],
			"op_hint": one of ["assertion", "negation", "completion", "correction", "uncertain"],
			"polarity": one of ["positive", "negative", "neutral"],
			"scope_hint": string or null,
			"time_relation": string or null,
			"time_start": string or null,
			"time_end": string or null,
			"certainty": float,
		}
		]
	}
	Final requirements
	- Return ONLY the JSON array.
	- The array must contain exactly one element per input atomic fact item.
	- Preserve exact input order.
	- Copy the exact input fact_id into each corresponding output object.
	- Ensure strict one-to-one correspondence between input items and output objects.
	- Never drop, merge, split, reorder, or rename any fact_id.
	Now produce ONLY the JSON array for {{atomic_facts}}.
\end{promptbox}
\begin{promptbox}{Prompt 3: \texttt{<Query Structured Extraction>}}
	You are a semantic query parser for conversational memory retrieval.

	Your task is to convert ONE user query into ONE normalized retrieval frame for a memory system.
	
	You must output ONLY valid JSON matching the exact schema requested.
	
	Do not output any explanation, markdown, or extra text.
	
	This output is NOT a memory write action.
	
	You only produce a local retrieval IR for the current query.
	
	Do NOT invent facts, answer the query, or assume any memory content exists.
	
	Input
	
	- Current query (single string):
	
	{{query}}
	
	Output format
	
	- Return ONE JSON object (NOT an array).
	
	Goal
	
	- Parse the query into a normalized retrieval frame that can be used to search memory.
	
	- Extract the main semantic target of the query: subject / predicate / object / scope / time.
	
	- When the query is underspecified, prefer null over hallucination.
	
	Normalization rules
	
	1) raw_query
	- Copy the original query string exactly into "raw_query".
	2) Subject normalization (name-first rule)
	- If the query contains an explicit person name (e.g., "Alice", "Peter"), use that name as subject.
	- If multiple names appear, choose the primary person whose memory is being queried; if unclear, use null.
	- Use subject="user" when the query clearly refers to the user via first-person language ("I", "me", "my", "mine") and there is no explicit person name that should be the subject.
	- If the query is clearly about the assistant ("you", "your"), set subject="assistant" unless an explicit person name overrides it.
	- If the target is a third party but unnamed, use a concise grounded role label if clearly stated (e.g., "mother", "manager"); otherwise null.
	- If the query is generic and no subject can be grounded, use null.
	3) Predicate normalization (slot-level, canonical, reusable)
	- Predicate must be SLOT-LEVEL in lower_snake_case.
	- It should represent the semantic slot being queried, not the surface wording.
	Good: "food_preference", "dietary_restriction", "travel_plan_destination", "travel_plan_time",
	"book_hotel_task", "hotel_budget_max", "meeting_time", "relationship_type", "health_state"
	Bad: "like", "want", "go", "book", "tell_me"
	- Do NOT encode tense, negation, or uncertainty into the predicate.
	- Choose the most specific stable slot supported by the query.
	- If the query asks broadly across a domain and no single slot is identifiable, choose a reasonable domain-level slot if grounded; otherwise use null.
	4) Object normalization (query target / filter value)
	- Object should be concise and canonical.
	- Use object when the query specifies a target value, entity, or filter.
	Examples:
	- "Did I say anything about cilantro?" -> object = "cilantro"
	- "What was my budget for the Shanghai trip?" -> object = "Shanghai"
	- "Do I have plans for Tokyo?" -> object = "Tokyo"
	- If the query is asking for the missing value itself rather than filtering by a known value, use null.
	Examples:
	- "What food do I like?" -> object = null
	- "What is my hotel budget?" -> object = null
	- Normalize places, foods, numbers, and entities into concise canonical forms where possible.
	- Do not invent unstated values.
	5) query_type must be one of:
	["preference", "state", "plan", "task", "constraint", "other"]
	Decision guidance
	- preference: likes, dislikes, favorites, wants, avoids, tastes
	- state: status, condition, identity, relationship, situation, possession, health, residence
	- plan: future intentions, trips, scheduled intentions, upcoming arrangements
	- task: to-dos, actions to complete, booked/done/cancelled task instances
	- constraint: budgets, limits, requirements, restrictions, must/must not conditions
	- other: when none of the above fits clearly
	Choose the single best primary type for the query.
	6) need_current_only (boolean)
	Set "need_current_only" to true when the query is asking for the current / active / latest valid memory value, even if phrased generally.
	Set "need_current_only" to true for cases like:
	- current preference/state/constraint
	- active plan or next upcoming plan
	- current task status
	- generic present-time retrieval with no explicit historical slice
	Examples:
	- "What food do I like?" -> true
	- "Am I allergic to anything?" -> true
	- "Where am I traveling next?" -> true
	- "What is my hotel budget?" -> true
	Set "need_current_only" to false when the query explicitly asks for:
	- a past or future bounded time slice
	- historical comparison or change over time
	- a specific prior episode / old value / earlier version
	- all matching memories rather than only the currently valid one
	Examples:
	- "What did I want last week?" -> false
	- "What was my budget for the Shanghai trip?" -> false
	- "What plans do I have in May?" -> false
	- "How have my food preferences changed?" -> false
	When unclear, default to true.
	7) Time extraction
	- Extract time only from what is explicitly grounded in the query itself.
	- If the query contains an absolute date or date range, normalize to ISO 8601 where possible:
	- date: "YYYY-MM-DD"
	- datetime: "YYYY-MM-DDTHH:MM:SS$\pm$HH:MM"
	- If the query contains a clear month or year-only reference, use the broadest grounded range:
	- "May 2026" -> time_start="2026-05-01", time_end="2026-05-31"
	- "2026" -> time_start="2026-01-01", time_end="2026-12-31"
	- If the query contains a relative time expression that cannot be safely anchored from the query alone
	(e.g., "next week", "last month", "tomorrow"), set time_start=null and time_end=null.
	- Do NOT assume a hidden current date.
	- If no time is stated, set time_start=null and time_end=null.
	8) scope_hint
	- Use scope_hint to represent the underlying instance or retrieval scope when possible.
	- Prefer a compact stable pattern:
	"<domain>:<main_entity>:<time_anchor_or_label>"
	- Examples:
	- "trip:shanghai:2026-03"
	- "task:book_hotel:trip:shanghai"
	- "dietary:general"
	- scope_hint is especially useful when the query refers to:
	- a specific trip, event, booking, or task instance
	- a domain-filtered retrieval scope
	- an unanchored relative time phrase that helps identify the instance
	- If no meaningful scope can be identified, use null.
	9) Unknown handling
	- If a field is not stated or cannot be grounded from the query, use null.
	- Do NOT hallucinate names, dates, places, budgets, IDs, or task instances.
	- Do NOT answer the query.
	- Do NOT convert the query into a memory fact; this is a retrieval IR only.
	Required JSON schema
	{
		"raw_query": string,
		"subject": string or null,
		"predicate": string or null,
		"object": string or null,
		"query_type": one of ["preference", "state", "plan", "task", "constraint", "other"],
		"need_current_only": boolean,
		"time_start": string or null,
		"time_end": string or null,
		"scope_hint": string or null,
	}
	Now produce ONLY the JSON object for {{query}}.
\end{promptbox}

\begin{promptbox}{Prompt 4: \texttt{<Evaluate Evidential Adequacy}}
	You are an expert evaluator for evidence sufficiency in question answering.
	
	Your task is to assess whether the provided retrieved context contains sufficient evidence to answer the question and support the gold answer.
	
	## Evaluation Goal
	Determine whether the retrieved context provides enough evidence for a model or human reader to correctly answer the question with the gold answer, using only the information in the context.
	
	Focus only on evidence sufficiency, not answer fluency, writing quality, or general topical relevance.
	
	## Core Principle
	
	A context is evidence-sufficient if it contains enough explicit or strongly inferable information to justify the gold answer as the correct answer to the question, without requiring important missing facts or unsupported assumptions.
	
	## Important Constraint
	
	Use the gold answer only as a reference target for evaluation.
	
	Do NOT treat the gold answer itself as evidence.
	
	The gold answer is only supported if the context supports it.
	
	## Required Evaluation Procedure
	
	Before giving the final answer, perform the following reasoning internally:
	
	1. Read the question to identify what must be known to answer it.
	
	2. Break the question into the minimal evidence components needed for answering.
	
	3. Check whether the retrieved context contains those required components.
	
	4. Determine whether the gold answer is:
	
	- directly supported,
	
	- indirectly but reasonably inferable,
	
	- only partially supported,
	
	- or unsupported.
	
	5. Judge whether the context is sufficient on its own, without outside knowledge.
	
	6. Then score each dimension separately and compute the final total score.
	
	## What counts as sufficient evidence
	
	Treat the context as sufficient when:
	
	- it explicitly states the answer; or
	
	- it contains enough connected evidence to derive the gold answer with only minor, reasonable inference; and
	
	- there is no critical missing step needed to justify the gold answer.
	
	## What counts as insufficient evidence
	
	Treat the context as insufficient when:
	
	- the key fact needed to answer the question is missing;
	
	- the context only gives vague or partial clues;
	
	- the gold answer cannot be singled out from the context;
	
	- multiple plausible answers remain;
	
	- the answer would require outside knowledge, guesswork, or unsupported assumptions;
	
	- the context mentions related facts but not enough to justify the gold answer.
	
	## Distinguish these cases carefully
	
	### 1. Fully sufficient
	
	The context clearly contains enough evidence to support the gold answer.
	
	### 2. Mostly sufficient
	
	The context supports the gold answer, but some light synthesis or minor inference is required.
	
	### 3. Partially sufficient
	
	The context contains some relevant evidence, but not enough to fully justify the gold answer.
	
	### 4. Weakly sufficient
	
	The context is loosely related, but lacks important evidence needed to justify the gold answer.
	
	### 5. Insufficient
	
	The context does not support the gold answer at all.
	
	## Do NOT confuse sufficiency with these
	
	Do NOT reward the context merely because:
	
	- it is topically related;
	
	- it mentions the same entities;
	
	- it contains overlapping keywords;
	
	- it looks detailed but does not actually justify the answer.
	
	Do NOT penalize simply because:
	
	- evidence is distributed across multiple parts of the context;
	
	- a small amount of reasonable synthesis is required.
	
	## Scoring Dimensions
	
	Score the retrieved context on the following four dimensions.
	
	### A. Evidence Coverage (0-40)
	
	Does the context contain the key facts required to answer the question?
	
	### B. Evidence Directness (0-20)
	
	How directly does the context support the gold answer?
	
	### C. Evidence Completeness (0-20)
	
	Does the context provide a complete justification, rather than only partial clues?
	
	### D. Answer Determinability (0-20)
	
	Can the gold answer be confidently determined from the context, or does ambiguity remain?
	
	## Scoring Rules
	
	- Start each dimension from its full score.
	
	- Deduct points when required evidence is missing, incomplete, indirect, or ambiguous.
	
	- Deduct more when the missing evidence is central to answering the question.
	
	- If the gold answer is explicitly stated and clearly justified, assign a high score.
	
	- If the context is only partially useful, give a mid-range score.
	
	- If the context does not support the gold answer, assign a low score.
	
	- Final total score must equal:
	
	Evidence Coverage + Evidence Directness + Evidence Completeness + Answer Determinability
	
	- The final total score must be an integer between 0 and 100.
	
	## Verdict Mapping
	
	Use the following mapping for the final verdict:
	
	- 90-100: "fully_sufficient"
	
	- 75-89: "mostly_sufficient"
	
	- 50-74: "partially_sufficient"
	
	- 25-49: "weakly_sufficient"
	
	- 0-24: "insufficient"
	
	## Output Requirements
	
	Return JSON only.
	
	Do not include markdown fences.
	
	Do not include any text before or after the JSON.
	
	Now evaluate the following input.
	
	Question:
	{{question}}
	
	Gold Answer:
	{{gold_answer}}
	
	Retrieved Context:
	{{ctx}}
\end{promptbox}
\begin{promptbox}{Prompt 5: \texttt{<Evaluate Internal Coherence>}}
	You are an expert evaluator for agent memory retrieval.
	
	Your task is to evaluate the internal consistency of retrieved context for a given question.
	
	You must determine whether the retrieved context contains contradictions or mutually incompatible claims.
	
	## Evaluation Objective
	
	Assess whether the retrieved context is internally consistent with respect to answering the question.
	
	Focus only on consistency, not relevance, completeness, helpfulness, or writing quality.
	
	A contradiction exists when two or more parts of the retrieved context make claims about the same entity, event, attribute, relationship, intention, or state that cannot both be true under the same reasonable interpretation.
	
	## Required Evaluation Procedure
	
	Before giving the final answer, perform the following reasoning internally:
	
	1. Read the question to understand the target entity/event/fact.
	
	2. Extract the main factual claims from the retrieved context.
	
	3. Group claims that refer to the same entity, event, state, relationship, or user intention.
	
	4. Compare only claims about the same underlying target or fact.
	
	5. Distinguish among:
	
	- clear contradiction,
	
	- likely contradiction,
	
	- weak / borderline tension,
	
	- temporal update,
	
	- complementary information,
	
	- or simple difference in granularity.
	
	6. Then score each dimension separately and compute the final total score.
	
	Do not treat every difference as a contradiction.
	
	## What counts as contradiction
	
	Count the following as contradiction candidates:
	
	### 1. Factual / attribute conflict
	
	Examples:
	
	- different names, ages, occupations, locations, dates, quantities, preferences, or ownership for the same subject;
	
	- one snippet says the user dislikes coffee, another says coffee is their favorite drink.
	
	### 2. Temporal conflict
	
	Count as contradiction only when the snippets imply the same time frame but incompatible states.
	
	### 3. Relational conflict
	
	Examples:
	
	- one snippet says A manages B;
	
	- another says B manages A;
	
	when both refer to the same context and time.
	
	### 4. Goal / intention / preference conflict
	
	Examples:
	
	- one snippet says the user wants only vegetarian restaurants;
	
	- another says the user explicitly wants a steakhouse recommendation;
	
	without any temporal or contextual explanation.
	
	## What does NOT count as contradiction
	
	Do NOT penalize the following:
	
	1. Missing information
	
	2. Different levels of granularity
	
	3. Complementary facts
	
	4. Paraphrases
	
	5. Reasonable updates over time
	
	6. Uncertainty or hedging unless it clearly conflicts with another claim
	
	## Scoring Dimensions
	
	Score the retrieved context on the following four dimensions.
	
	### A. Entity / Fact Consistency (0-35)
	
	Evaluate whether the context contains incompatible factual or attribute-level claims about the same entity or event.
	
	### B. Temporal Consistency (0-25)
	
	Evaluate whether the context maintains a coherent timeline and avoids incompatible states in the same implied time frame.
	
	### C. Relational Consistency (0-20)
	
	Evaluate whether relations among people, roles, objects, or events are mutually compatible.
	
	### D. Goal / Preference Consistency (0-20)
	
	Evaluate whether goals, intentions, plans, constraints, or preferences mentioned in the context are mutually compatible.
	
	## Scoring Rules
	
	- Start each dimension from its full score.
	
	- Deduct points only for real contradictions or likely contradictions.
	
	- Deduct more when contradictions are explicit, severe, central, or repeated.
	
	- Deduct less for ambiguity or weak tension.
	
	- If a dimension is not really involved, keep its score high unless there is a clear contradiction.
	
	- Final total score must equal:
	
	Entity/Fact score + Temporal score + Relational score + Goal/Preference score
	
	- The final total score must be an integer between 0 and 100.
	
	## Verdict Mapping
	
	Use the following mapping for the final verdict:
	
	- 90-100: "fully_consistent"
	
	- 75-89: "mostly_consistent"
	
	- 50-74: "partially_inconsistent"
	
	- 0-49: "highly_inconsistent"
	
	## Output Requirements
	
	Return JSON only.
	
	Do not include markdown fences.
	
	Do not include any text before or after the JSON.
	
	Now evaluate the following input.
	
	Question:
	{{question}}
	
	Retrieved Context:
	{{ctx}}
\end{promptbox}

\section*{Acknowledgments}
This work was supported by the National Key Research and Development Program under Grant 2024YFB4506200, the Science and Technology Innovation Program of Hunan Province under Grant 2024RC1048, Key Research and Development Program of Hunan Province under Grant 2026QK3002, the Hunan Provincial Foundation for Innovative Research Groups under Grant 2026JJ10007.

\bibliography{aaai2027}


\end{document}